%% file: empty.tex
\documentclass[10pt,a4paper]{article}
\usepackage{graphicx}
\usepackage{natbib}
\usepackage{hyperref}
\usepackage{multirow}
\usepackage{xcolor}
\newcommand{\lighthline}{\noalign{{\color{black!40}\hrule height 0.25pt}}}
\usepackage{pgfplots}
\pgfplotsset{compat=1.17}
\definecolor{barblue}{RGB}{64,110,160}
\usepackage{siunitx}
\title{Why Satoshi was a GPU miner}
\author{Timo Hanke} 
\date{December 31, 2026}   

\begin{document}
\maketitle

\begin{abstract}
  It is known that a large Bitcoin miner,
  assumed to be Satoshi Nakamoto,
  mined about 1.1M bitcoin right after the genesis of the Bitcoin blockchain.
  Sergio Lerner discovered this in 2013
  when he detected patterns in the nonce and extranonce values of early Bitcoin blocks
  that deviate from what the standard Bitcoin client software would produce.
  The patterns allowed him to group the blocks and attribute them all to a single miner.

  Here, we analyze the nonce and timestamp data embedded in Bitcoin blocks in even greater detail.
  Our analysis proves that five GPUs were used with a combined peak hashrate of over 70 MH/s,
  that the chip was the Nvidia G94,
  found in the GeForce 9600 GT,
  and that the miner was written in CUDA.
  These findings add to the evidence that the operator was Satoshi Nakamoto himself.

\end{abstract}

\section{Introduction}

Satoshi is said to have mined over 20,000 of the first 50,000 Bitcoin blocks.
How can we possibly know which blocks Satoshi mined,
or how many, or with which hashrate and hardware?

In the early days of Bitcoin,
each Bitcoin mining setup, even a single machine running the standard Bitcoin client,
left traces of its inner workings and inner state in the blocks that it found and published.
Those traces, alone or combined, act as a fingerprint of the mining setup that found the block.
When observed across blocks,
the fingerprints allow us to group blocks that belong to the same miner.
Typically, traces are based on nonce, extranonce, timestamp and block height and their relation to each other.

Several factors made the fingerprint signal strong,
and those factors held only in the early days.
For example, it helped that the difficulty was low,
that the network carried almost no transactions,
that everyone used the same mining software,
and that the mining software was written the way it was.

Sergio Lerner was the first to discover that such analysis was possible.
In 2013, he studied the extranonce patterns \citep{lerner2013-4}
and later the nonce distribution \citep{lerner2013-9}
and concluded that Satoshi had mined around 1.1M bitcoin in the early days.

We proceed in several steps, from simple to more complex,
gradually learning more about Satoshi's mining setup.
At each step we use the simplest argument that works
and assume as little background as possible. 

We start with an analysis of the nonce distribution over time,
which already gives us a lot of interesting information.
It also lets us define the eras that are best used in the subsequent analysis.

Next is the timestamp analysis.
Surprisingly, a purely statistical analysis of the timestamps in Satoshi's blocks
yields an estimated peak hashrate of around 72 MH/s.
This already points strongly to GPUs.

We then dig much deeper by re-mining all Satoshi blocks.
This again uses the nonce information.
It lets us determine exactly what GPU hardware was used.

\section{Nonce distribution}

The nonce space consists of 4 bytes in the block header that the miner can iterate through in a brute-force search
for a valid block.
The $2^{32}$ nonces can be tried in any order.
When one succeeds,\footnote{i.e.\ the double SHA-256 of the block header meets the target}
the block can be published.

Here we analyze how many blocks Satoshi mined over time,
without yet identifying exactly which ones.

\subsection{Satoshi excess}

\citet{lerner2013-9} looked at the distribution of nonces in the early Bitcoin blocks and discovered something unexpected:
certain values for the first byte appeared significantly more frequently than others.
This is shown in Figure \ref{fig:nonce-lsb1} below.

\input{figures/nonce-lsb.tex}

The standard Bitcoin client's mining loop increments the nonce in little-endian (LE) representation,
i.e. the first byte is the least-significant one (LSB).
The loop rarely resets the nonce: at most once every 60\,s, or when a new chain tip arrives.
Since the LSB increments the fastest,
the resets have no measurable impact on the distribution of values in this byte.
Therefore, a uniform distribution is expected for blocks produced by the standard client.

This is exactly what we see in all buckets without excess:
they reflect the background activity of miners using the standard client.
We can calculate their average contribution per bucket by ignoring the buckets with excess
and taking the average only over the buckets without excess.
That average comes out to 217.1 blocks per bucket.
We assume the standard miners mined the same number of blocks in the buckets with excess.
The portion above this average in the buckets with excess must have been mined by non-standard miners.
This is shown in Figure \ref{fig:nonceexcess} below. 

\input{figures/nonce-excess.tex}

We assume here that all non-standard mining came from a single entity
and that this entity was Satoshi.

\subsection{Satoshi chunks}

The histograms show that 
Satoshi's setup mined only a subset of the nonce space:
some nonce values clearly never occur.   
According to \citet{lerner2020-8},
the subset of the nonce space that was mined by Satoshi was determined by Kim Nilsson.
It does not align exactly with the buckets in the histogram
or with any other byte or bit boundary.
Instead, the subset is made up of five chunks of size $R = \num{163840000}$ each. 
They are the big-endian ranges $[n\cdot R,(n+1)\cdot R)$ for $n=0,2,3,4,5$.
We call these ranges the {\em Satoshi chunks}, or {\em chunks} for short,
and index them by $n$ (where $n=1$ does not occur). 

The big-endian reading makes the first byte the most-significant one (MSB).
For reference, 
each chunk spans about 9.76 values of the first byte.
The chunk ranges are marked in Figure \ref{fig:nonceexcess} below the buckets,
along with their corresponding BE scale above.
The original histogram hinted at what the chunks were but did not define them precisely.

We will drop the first-byte values from now on
and base the rest of the nonce analysis solely on chunks.
We call a nonce produced by the standard client a {\em standard nonce}
and a nonce produced by Satoshi's setup a {\em Satoshi nonce}.

What is the probability that a standard nonce falls in a chunk?
The chunk size $R$ is a multiple of $2^{18}$ ($R = 2^{18}\cdot 625$)
and a chunk is defined in BE reading.
Which chunk a nonce falls in therefore depends only on the first 14 bits (32 - 18 = 14).
But the standard client cycles through the first 14 bits fastest
(because it counts in LE reading).
It goes through 14 bits quickly enough that nonce resets don't matter\footnote{
At an expected hashrate of 400 KH/s it takes the client $2^{14}/\num{400000} = 0.04$ seconds.
This is short compared with the 60\,s or more between nonce resets.
}.
The distribution of standard nonces over the first 14 bits is therefore still uniform,
as it was over the first 8 bits, by the same argument.
Hence, the probability of falling in a chunk is $R/2^{32} = 3.81\%$ for each chunk.

\subsection{Satoshi excess over time during difficulty 1}

We get a better picture of Satoshi's mining activity if we plot the Satoshi excess over time.
We are now interested in 6 buckets --- the 5 Satoshi chunks and the ``outside''
which is everything else\footnote{including chunk 1, which isn't used by Satoshi}.
Each chunk represents a portion $R$ of the nonce space
and the outside represents $2^{32} - 5R \approx 21.2R$.

To plot the buckets over time we compute a histogram for each 24-hour window.
For each window we have a total block count
$$n=c_0+c_2+c_3+c_4+c_5 + o$$
where $c_i$ blocks are in chunk $i$ and $o$ are outside.
Now we normalize by defining $c'_i = c_i -\frac{o}{21.2}$ and $o' = (1+\frac{5}{21.2})o$.
The $c'_i$ and $o'$ still sum up to $n$
and those are the values we plot over time
for the difficulty 1 era.
We do this in 12-hour steps, so the 24-hour windows overlap.
The result is Figure \ref{fig:nonce-excess} below.

\begin{figure}[!htbp]
  \centering
  \includegraphics[width=1.0\textwidth]{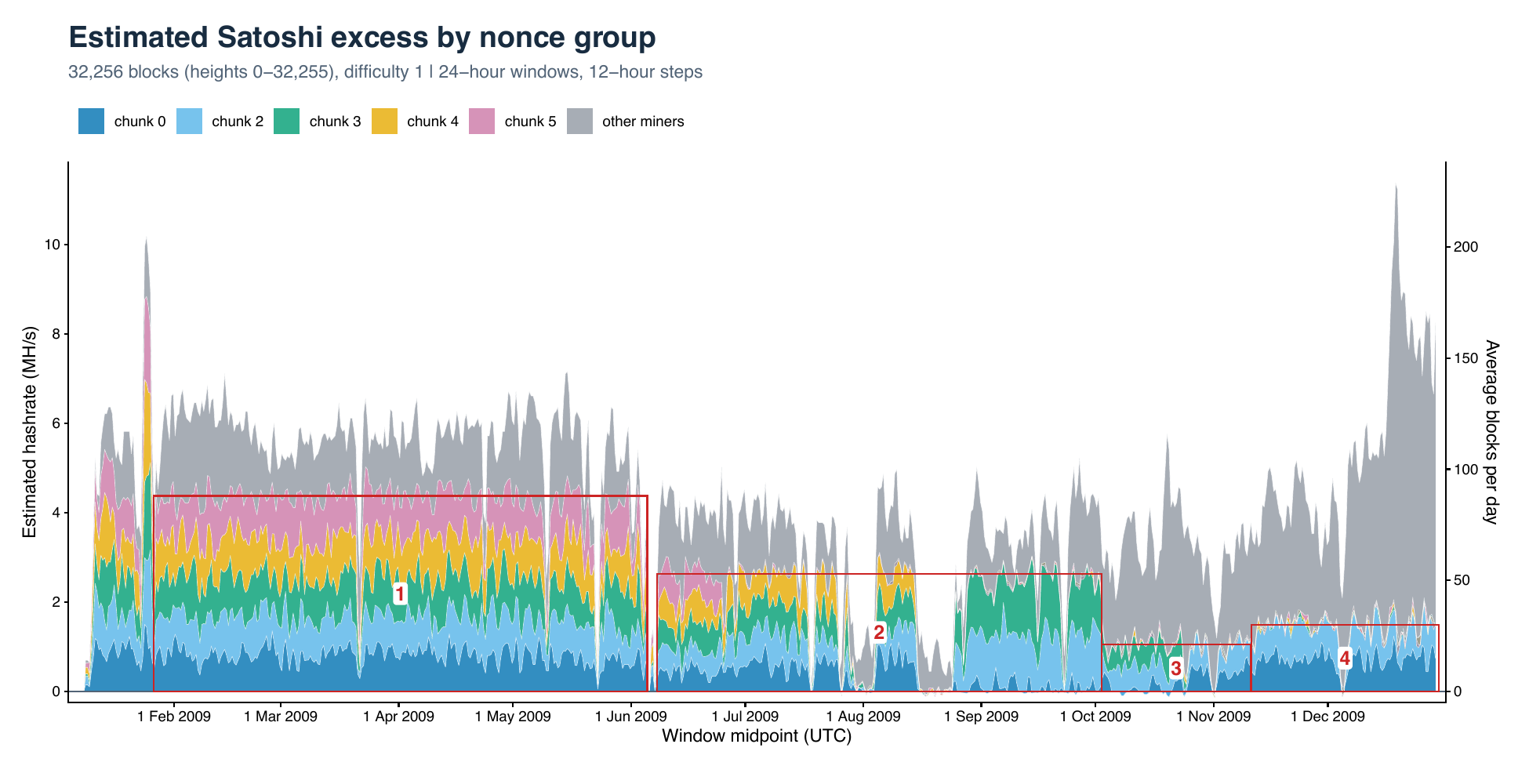}
  \caption[Nonce excess]{Satoshi nonce excess during difficulty 1.
  Blocks per day mined by Satoshi in each chunk,
  and blocks mined by all other miners at any nonce (gray).
  Averaged over 24h windows, plotted at 12h steps.
  The difficulty 1 period lasted 16 epochs (32,256 blocks). 
  }
  \label{fig:nonce-excess}
\end{figure}

We see how Satoshi's mining activity changed over time.
At first, five chunks were active,
then the chunks dropped out one after another, 
down to two chunks at the end.
There are also outages in which Satoshi's output dropped to 0
but came back afterward with the same number of chunks active as before.

We can identify eras in which the output was constant.
They are marked by red frames and numbered 1--4.
The height of the red box is fitted by eye to the average block output outside of downtimes.
Interestingly,
an era is defined not by the number of chunks that were active
but only by the block production rate.
In eras 2 and 3,
the block production rate stays constant while the number of active chunks varies.
The precise measured per-era data is listed in Table \ref{table:4-eras}.

The ``genesis era'' before era 1 was characterized by a frequently changing block output.
It has a spike where the block output doubles\footnote{known as the double helix}
right before era 1 starts.

Because the difficulty is constant throughout the plot,
the block count (right-side scale) is proportional to the effective hashrate
(left-side scale).
From the spike we can tell that Satoshi's peak hashrate was at least 8.8 MH/s.

\begin{table}[!htbp]
  \centering
    \begin{tabular}{rrrcrrrc}
    \hline
    Era & start & end & Date & length & \multicolumn{3}{c}{Satoshi excess} \\
    &&&(2009)&& \multicolumn{2}{c}{blocks} & hashrate \\
    &&&& days & total & avg. & MH/s \\
    \hline
    1 & 1,921 &16,563  & 01-26 to 06-05 & 129.8 & 10,946 & 89.3 & 4.4 \\
    2 & 16,592&24,228 & 06-07 to 10-02 & 118.3 & 4,909 & 53.9 & 2.7 \\
    3 & 24,231&26,793& 10-02 to 11-10 & 39.2 & 761 & 21.2 & 1.1 \\
    4 & 26,798&32,244& 11-10 to 12-30 & 49.4 & 1,404 & 30.7 & 1.5 \\
    \hline
    \end{tabular}
  \caption{
    Definition of the eras and their measured Satoshi excess.
    ``avg.''\ is the daily average, total divided by length, but adjusted for Satoshi's downtime.
    ``hashrate'' is calculated from avg.\, i.e.\ it is Satoshi's effective hashrate outside of downtime. 
  }
  \label{table:4-eras}
\end{table}

Was each chunk mined by a different hardware unit
or were they all mined by the same unit?
Most of the time, all active chunks had the same output.
But in one period, from late August to October 2009,
the output of chunk 0 dropped relative to the other active chunks.
This suggests one unit was having problems,
so we conclude the chunks were mined by separate units.

If they were separate units were they independent or all controlled by one machine?
The fact that output was controlled rather than hashrate already tells us that they were jointly controlled.
It would be difficult for independent units to achieve that because they would have to know each other's output.
Another sign is the synchronicity between them:
changes always affected all active units simultaneously.
This applies for example to how chunks disappear and re-appear during outages,
and how they adjust their output from one era to the next
or when a unit is taken offline in the middle of an era.

\subsection{Satoshi excess over time during rising difficulty}

\begin{figure}[!htbp]
  \centering
  \includegraphics[width=1.0\textwidth]{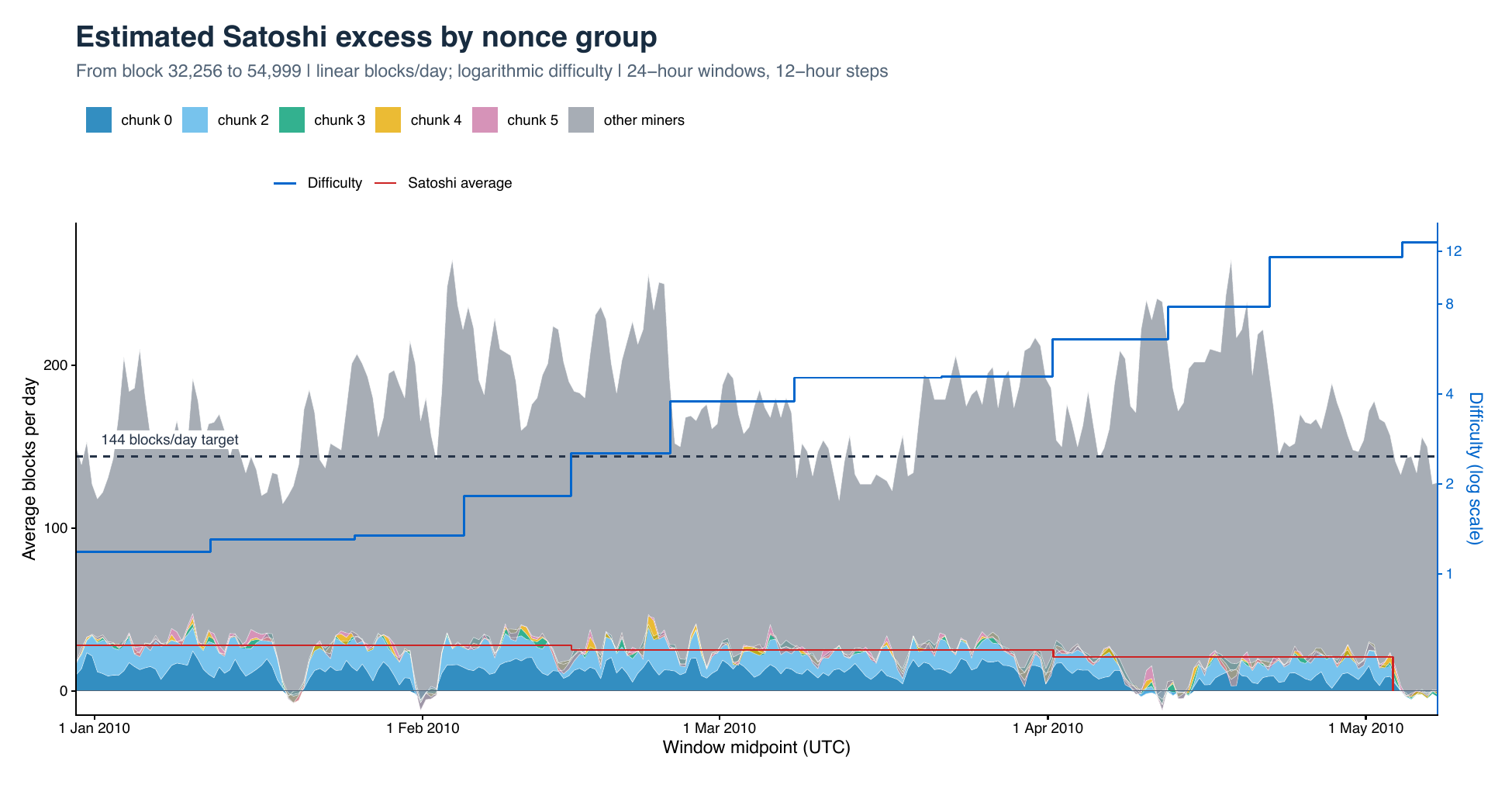}
  \caption[Nonce excess]{Satoshi nonce excess during rising difficulty.
  Blocks per day mined by Satoshi in each chunk,
  and blocks mined by all other miners at any nonce (gray).
  Averaged over 24h windows, plotted at 12h steps.
  The first 11 epochs with difficulty greater than 1 are covered.
  }
  \label{fig:rising-diff}
\end{figure}

The Satoshi excess continues into the rising difficulty period of 2010
until it stops on May 3, 2010.
This period is shown in Figure \ref{fig:rising-diff}.

Satoshi's block production remains almost constant
while the difficulty rises 12-fold.
This shows again that it was the output rate, not the hashrate, that was controlled.
The per-epoch data is shown in Table \ref{table:E-eras} below.
We can see that Satoshi's setup had headroom
and wasn't running at capacity before.
In the last active epoch the effective hashrate was 11.4 MH/s with two units,
or 5.7 MH/s per unit.
For comparison,
the first public post about a GPU miner reported a speed of 3.3--3.8 MH/s
\citep{hanyecz2010}.

\begin{table}[!htbp]
  \centering
  \begin{tabular}{rrcrrrrc}
  \hline
  Epoch & start & Date & difficulty & length & \multicolumn{3}{c}{Satoshi excess} \\
  &&(2009/10)&&& \multicolumn{2}{c}{blocks} & hashrate \\
  &&&& days & total & avg. & MH/s \\
  \hline
  E16 & 32,256 & 12-30 & 1.18 & 12.7 & 369 & 30.5 & 1.8 \\
  E17 & 34,272 & 01-11 & 1.31 & 13.6 & 328 & 30.8 & 2.0 \\
  E18 & 36,288 & 01-25 & 1.34 & 10.3 & 213 & 29.2 & 2.0 \\
  E19 & 38,304 & 02-04 & 1.82 & 10.1 & 286 & 29.9 & 2.7 \\
  E20 & 40,320 & 02-14 & 2.53 & 9.4 & 261 & 28.4 & 3.6 \\
  E21 & 42,336 & 02-24 & 3.78 & 11.7 & 311 & 27.2 & 5.1 \\
  E22 & 44,352 & 03-08 & 4.53 & 13.9 & 330 & 24.2 & 5.5 \\
  E23 & 46,368 & 03-21 & 4.57 & 10.5 & 265 & 26.6 & 6.0 \\
  E24 & 48,384 & 04-01 & 6.09 & 10.9 & 166 & 23.9 & 7.2 \\
  E25 & 50,400 & 04-12 & 7.82 & 9.5 & 118 & 17.1 & 6.6 \\
  E26 & 52,416 & 04-21 & 11.46 & 12.5 & 232 & 19.9 & 11.4 \\
  \hline
  \end{tabular}
  \caption{Satoshi excess in the rising difficulty epochs.
  ``block avg.''\ refers to the daily average. It is the total divided by length but adjusted for Satoshi's downtime.
  ``hashrate'' is calculated from the average daily blocks, so it is Satoshi's effective hashrate outside of downtime. 
  }
  \label{table:E-eras}
\end{table}

\section{Block time analysis}

We now look at the distribution of Satoshi's block times.
By {\em block time} we mean the time it took his setup to mine a block.
This can be estimated from the timestamp difference between consecutive Satoshi blocks in the chain.

For a continuously running miner with a constant hashrate
the distribution is exponential,
and thus fully determined by its mean.
The mean, in turn, depends only on the hashrate and difficulty.
\citet{lerner2020-6} had already found
that the actual timestamps in early blocks follow a vastly different distribution.\footnote{
Lerner has a figure equivalent to our Figure \ref{fig:satoshi-blocktimes}.}

For the analysis we need to know which individual blocks were mined by Satoshi,
not just how many there were.
Identifying the blocks requires inspecting the extranonces.
We used our own list but any existing external list such as Lopp's
\citep{lopp} or Lerner's \citep{satoshiblocks} will produce the same result.\footnote{
  The differences between the external lists and ours are too small to impact the results of this section.
}

\subsection{The main era}

We need an era where hashrate and difficulty were constant.
Since we do not yet understand how different chunks interact with each other,
it is also best to pick an era with a constant number of active chunks.
Era 1 is the obvious candidate.
A further benefit is that other miners' share of the hashrate was low,
which keeps the orphan rate low.

We need to clean the data of restarts, downtime, network stalls and orphaned blocks,
all of which show up as stretched block times.
As the distribution thins out before 30 minutes,
we conclude that any block time above 30 minutes must be stretched,
and we therefore drop it from the data.
Note, though, that this may not remove all bias:
an event that stretches a block time
without pushing it past 30 minutes
stays in the data.
We have to accept that bias.

\input{figures/hist-1.tex}

The resulting histogram in Figure \ref{fig:satoshi-blocktimes}
does not show an exponential distribution. 
It has a gap from 0 to 300\,s, a ramp-up from 300 to 480\,s, a plateau from 480 to 1500\,s, and an exponential part from 1500 to 1800\,s.
The shape after the gap can be produced by a uniform wait plus an independent exponential,
as we show in Figure \ref{fig:densityfunc}.

\input{figures/density.tex}

We can easily fit this shape to the histogram and read off the parameters.
The uniform wait ends where the exponential decay begins.
In the histogram that is at 1500\,s. 
This suggests that Satoshi's setup waited a fixed 5 min.\ (300\,s) after each of its own blocks,
then added a uniformly random wait of 0--20 min.\ (1200\,s),
and then started a mining burst until it found a block.
Only one parameter is left to fit:
the mean of the exponential part. 

We make one more observation before the fit.
In the raw data, the floor of the block time is actually 312\,s, not 300\,s,
as can be seen in the higher resolution histogram in Figure \ref{fig:hist-2}.
\input{figures/hist-2.tex}

Since everything else aligns to whole minutes we do not believe that Satoshi
chose a fixed waiting period of 312 seconds.
A better explanation is that the fixed wait was 5 minutes 
and that the additional 12\,s gap is an artifact of timestamp granularity.
In fact, the granularity is faintly visible in Figure \ref{fig:hist-2}
for a few more steps beyond 312\,s before it fades into the noise.

The effect of timestamp granularity is that a block that shows up in the data at 312\,s
was actually found anywhere between 300 and 312 seconds with equal probability,
and we don't know when exactly.
For our fit we therefore have to assume that it was found at the mean of the 300--312\,s interval,
i.e.\ at 306\,s.
In other words, the whole histogram needs to be shifted 6\,s to the left,
or, equivalently, the gap artificially extended by 6\,s.

Thus, our model is the distribution
$$Z = 306 + \mathrm{U}(0,1200) + \mathrm{Exp}(1/\tau)$$
where $\tau$ is the mean time it takes the burst to find a block.
The mean of $Z$ is then $306 + \frac{1200}{2} + \tau$.
Equating it to the measured mean of $966.42$\,s from Figure \ref{fig:satoshi-blocktimes} gives $\tau=60.42$\,s.
The plot with the rounded value $\tau=60$\,s can be seen in Figure \ref{fig:hist-fitted} below.

\input{figures/hist-fitted.tex}

A value of $\tau=60$\,s means that the mining bursts lasted 1 minute on average.
That translates to a burst hashrate of $2^{32}/60 = 71.6$ MH/s. 

The hardware was active only about 6.25\% of the time (its duty cycle):
on average, 15 min.\ of idle time was followed by a 1-minute mining burst ($1/16 = 6.25\%$),
producing one block every 16 min.

A duty cycle of 6.25\% and burst rate of $71.6$ MH/s give an average hashrate of $4.47$ MH/s
which matches the observed effective hashrate of $4.4$ MH/s above.  

Given that the wait settings throttle average hashrate,
there was no reason to implement a second throttling mechanism.
We therefore assume that the burst hashrate is equal to the hardware's full capacity.

For the five mining units working on the five chunks
this means that they were controlled jointly by a single orchestrator.
They were subject to the same fixed wait plus random wait and all started their bursts at the same moment.
When one unit found a solution the burst ended and they all stopped.
Their per-unit hashrate is therefore estimated to be $71.6 / 5 = 14.3$ MH/s. 


The evidence for GPU mining is now clear:
We have 5 cards with a hashrate of around $14.3$ MH/s
that each work on a dedicated nonce chunk of size $R$.
At $14.3$ MH/s a chunk of that size takes $11.5$\,s.
A GPU kernel that runs uninterrupted through $R$ nonces
and reports its results at the end
matches the observed timestamp granularity.

\subsection{Other eras}

We can read off the wait parameters for other eras as well
from their respective histograms.
We find that the constant wait never changes: it is always $w_{\mathrm{const}} = 5$ minutes.
The variable wait $w_{\mathrm{var}}$ doubles to 40 minutes in era 2,
then goes to 115 minutes in era 3,
and back down to 80 minutes for all remaining eras.

The mean burst time is inversely proportional to the number of active units
and proportional to difficulty. 
From its value $\tau = 60$\,s in era 1 it becomes
$$\tau' = \tau\cdot\mathrm{difficulty}\cdot\frac{5}{\mathrm{active\ units}}$$
in the other eras. 
This gives us a unified model to predict block output over all eras.
Mean block time is
$$\triangle = w_\mathrm{const} + \frac{w_\mathrm{var}}{2} + \tau' + 6\,\mathrm{s}.$$
The average number of blocks per day is $\frac{\num{1440}}{\triangle}$ in minutes.
Average hashrate is $\frac{\mathrm{difficulty}\cdot 2^{32}}{\triangle}$ in seconds.
The results are shown in Table \ref{tab:waitsettings}
and should be compared against the measured counterparts in Tables
\ref{table:4-eras} and \ref{table:E-eras}.

\input{figures/table-settings.tex}

Note that the model does not account for a change in orphan rate across eras.
It is calibrated on era 1 which presumably had a lower orphan rate
than the later eras.

The genesis era used various other settings, none of which lasted long.
For example, the constant wait was 0 min.\ during Jan 9--10 (blocks 1--38),
3 min.\ during Jan 10--12 (blocks 39--199),
and 5 min.\ from Jan 12 (block 200) onwards.
The variable wait seems to change as well,
but each setting was in effect too briefly to pin it down.
The double helix ran on the era 1 settings.

\clearpage
\section{The final proof}

When a GPU kernel runs concurrent threads,
it ``combs'' through the search space in parallel
rather than searching linearly.
The result is visualized in Figure \ref{fig:combtoy}.
The threads run in {\em waves}:
all threads of one wave step through their nonces together,
and the next wave starts only when they have finished.
Two solutions in different waves (a {\em cross-wave pair})
are therefore found in their natural order, lower nonce first.
For two solutions in the same wave (a {\em same-wave pair}),
the step time within the thread decides which is found first.

\input{figures/combtoy.tex}

We re-mined the Satoshi chunks in all Satoshi blocks in the difficulty 1 era
and found 384 with one additional solution in the same chunk as the published nonce,
and 8 with two additional solutions in that chunk.
This makes 400 same-chunk solution pairs in which one member of the pair is the published nonce. 
In 19 out of the 400 cases the smaller\footnote{
Note that the chunks are understood in big-endian byte-order
and so is any arithmetic statement in this section including ``smaller'' and ``larger''.
}
nonce was published,
in 381 cases the larger nonce.

The fact that the larger one is usually published does not necessarily point to a reversed
(backwards) search order. 
A simpler explanation is that the kernel threads did search in ascending order,
but there was a single solution register into which any solution was written,
overwriting any prior solutions.\footnote{
  We have already established from the timestamp granularity that the kernel always completed
  and was not interrupted by a solution.
}
That would be the most natural way to program it, since it avoids branching
on whether a solution already exists.
As a result, the later nonce wins.

\subsection{Waves}

\input{figures/pairs-scatter.tex}

We visualize the pairs in a scatter plot in Figure \ref{fig:pairscatter}.
The 19 pairs in which the smaller nonce was published appear below the diagonal (red)
and all other pairs above the diagonal (blue).

Interestingly, we can read off the number of waves from this plot as follows.
Assume there are $N$ waves.
We divide the plot into an $N\times N$ grid, creating square tiles of side length $R/N$ each.
$N$ tiles lie on the diagonal, all others lie off-diagonal.
Same-wave pairs fall into on-diagonal tiles,
cross-wave pairs fall into off-diagonal tiles.
We said above that for any cross-wave pair the natural order is preserved,
so the higher nonce wins
and the pair falls above the diagonal.
This means that all off-diagonal tiles below the diagonal must be empty.

We can see in Figure \ref{fig:pairscatter} that this is the case for $N=2,4,8$ but not for $N=16$.
Some of the $R/16$-sized tiles below the diagonal are non-empty (shaded red).
Therefore, the number of waves must be 8.

We can double-check this with a statistical argument:
With 8 waves about 1/8th of the 400 pairs are expected to be same-wave.
And about half of all same-wave pairs are expected to come out in natural order.
That means 400/16=25 are expected to come out in reversed order,
compared with 19 observed.

\subsection{Threads}

The range searched in a wave is $R/8 = \num{20480000}$.
Since a power of 10 is a programmer's choice, not something hardware imposes,
it is natural to assume that there were $\num{2048}$ threads 
programmed with a loop of $\num{10000}$ steps each.

To confirm this assumption we look at all the same-wave pairs
that we have, a total of 51.
We plot them in a scatter plot after reducing the nonces modulo $\num{10000}$.
The result is Figure \ref{fig:pairstep}.
The axes now display step time within the thread.

\input{figures/pairs-step.tex}

The fact that the dots are concentrated above the diagonal
proves that the step count ($\num{10000}$) is correct.
For any other factor of $R/8$ the plot does not look anything like this:
it has dots scattered over the lower half as well.

The card that matches $\num{2048}$ threads is the Nvidia GeForce 9600 GT (G94 chip).
It has 64 cores, grouped into 8 streaming multiprocessors (SM).
That creates thread blocks of 256 threads per SM.
Each SM has 8,192 32-bit registers which gives each thread in the block 32 registers.
Double SHA-256 can be comfortably implemented with 32 registers,
so the SM is perfectly capable of processing a 256 thread block at once.
The load does not fit well on any other cards that existed in 2008.
Smaller cards do not have enough registers to support a thread block of 256 threads.
Bigger cards with 96 or 128 cores do not align with the waves that we observed.

\subsection{The 4 exceptions}

There are still four unexplained pairs in Figure \ref{fig:pairstep}.
If our model of the GPU kernel is correct, then there cannot be any dots below the diagonal.
If the threads are truly in lockstep, then the later one in step time must always be the one published.

There are, however, a few observations that help solve the puzzle.
First, the dots below the diagonal sit near the diagonal.
This suggests that timing does play a role
because their steps are less than a quarter of a wave apart.\footnote{
Their internal step differences, i.e.\ distance from the diagonal, are 1,366, 1,650, 959 and 2,260 steps.
}

Second, the color of the dots is significant.
The color coding is the same as in Figure \ref{fig:pairscatter}.
Blue means the higher nonce was published, red means the lower nonce was published.
But here, a higher nonce also means a higher thread number. 
The four exceptional pairs are all blue.
This is consistent with an explanation in which, of two threads that we expected to run in lockstep (same wave),
the higher-numbered thread started later than the lower-numbered thread.
It does not explain why that happened, 
but it is the natural scheduling order.
If any of the pairs were red, then this explanation would not hold.

Third, the nonces in the exceptional pairs fall in different thread blocks.
We assume here 8 blocks of 256 threads on a 9600 GT card.
This is consistent with the previous explanation
because it means the two threads were mapped to different SMs.
And an SM that receives a later thread block might indeed fall behind an SM that received an earlier thread block.
If the two threads of one pair were in the same thread block,
then this explanation would not hold.
Inside a thread block no thread can fall behind.
The thread block is processed as a whole by one SM and the hardware guarantees lockstep.

Fourth, the exceptional pairs are all in the last three waves.\footnote{
  They are in waves 5, 6 and 7 (numbered 0--7).
}
This supports an explanation in which delay between SMs accumulates from wave to wave.  

A wave at $14.3$ MH/s\, takes about $1.43$\,s and is 10,000 steps long.
Translated into time, 2,260 steps correspond to 320\,ms.
So one SM fell behind another one by at least 320\,ms within a kernel time of under 12\,s.
That cannot be explained by jitter.

To convince ourselves that our results are still correct,
we bought three 9600 GT cards and reproduced exactly the results that Satoshi got on the 4 exceptional pairs.
That is, the ``earlier'' nonce was found later on our cards exactly as it was for Satoshi.
The result appears deterministic as it was reproduced in every run on each card.

We then micro-benchmarked the card to find the reasons for the delay between SMs.  
All SMs on the G94 share one 32 KB L3 cache
and that is where each warp reads its instructions from
(because the double SHA-256 code doesn't fit in the 8 KB L2 and 4 KB L1).
When reads from the shared L3 are congested,
the SMs are served in a fixed priority order.
Of any two SMs, the same one always loses out
and incurs a small delay.
Over time, the delays accumulate to hundreds of milliseconds.
The delays are deterministic and predictable, though.
They measured the same on all three cards, to within microseconds.

\section{Conclusions and speculation}

The results prove that the setup belonged to Satoshi
because no one else could have prepared a multi-card GPU mining rig
before genesis. 

We believe that the genesis block was mined with the same setup.
Its nonce lies in chunk 3.
Its hash has 43 zero bits, 11 more than a difficulty 1 block.
On average, it takes 2,048 normal blocks to find one that looks like the genesis block.
The timestamp is 3 January 2009, 18:15:05 UTC. 
The setup was perfectly capable of finding this block in the hours
between the publication of the Times headline and the block's timestamp.
For example,
the probability of finding such a block was 25\% after 12h
and 35\% after 18h.
Manipulating the timestamp was not necessary.
We believe that Satoshi simply let the setup run all day on the Times headline,
saved all blocks,
and at the end of the day picked the one with the lowest hash for the genesis block. 
He needed the header timestamp to match the headline's date.
This approach required no custom code.

Satoshi's motivation for building a GPU setup was to have capacity available to counter a 51\% attack.
He wanted to be one step ahead of attackers.
After all, he did not know before release how quickly Bitcoin would catch on.
Theoretically,
anyone could have built a GPU miner within months of genesis
and started attacking the early network. 
So he prepared 5 cards from the beginning to counter it.

A side effect was the plateau-shaped block time distribution.
The normal exponential distribution produces a lot of fast and slow blocks.
Fast blocks were useless at the time because there were no transactions.
They only took coins that could otherwise have gone to other miners, and they increased the difficulty.
Slow blocks make for a bad user experience.
The plateau shape allowed him to artificially concentrate blocks around 10 min.,
and that could have given early users a better user experience.

The chunk numbers 0,2,3,4,5 were likely the CUDA device numbers assigned to the cards by Windows.
And device number 1 must have been the one driving the display.

The genesis era was a phase of experimentation in which various settings were tried out.
It gave way to the main era, the longest stable phase.
In this context, the double helix could have been a last test before
leaving the setup untouched for a long time in the main era.

\bibliographystyle{plainnat}
\bibliography{refs}
\end{document}

%% file: figures/nonce-lsb.tex
\begin{figure}[!htbp]
\centering
\resizebox{0.85\textwidth}{!}{
\sbox0{\small\shortstack{excess\\18--59}}%
\def\nbanchora{north}\def\nbposa{0.01953125}\def\nbaligna{center}\def\nbanchorb{north}\def\nbposb{0.15234375}\def\nbalignb{center}%
\ifdim\dimexpr(\linewidth-5.8em)*34/256\relax<\dimexpr\wd0+0.5em\relax
  \def\nbanchora{north east}\def\nbposa{0.0390625}\def\nbaligna{right}\def\nbanchorb{north west}\def\nbposb{0.0703125}\def\nbalignb{left}%
\fi
\edef\nbxlab{\the\dimexpr 9pt+1.15em\relax}%
\def\nbavg{217.1}%
\begin{tikzpicture}
\begin{axis}[scale only axis, width=\dimexpr\linewidth-5.8em\relax, height=4.6cm, xmin=0, xmax=256, ymin=0, ymax=1600,
  xtick distance=32, minor x tick num=3, ytick distance=400, xlabel near ticks, ylabel near ticks, clip=false,
  xlabel style={at={(ticklabel cs:0.5,\nbxlab)}},
  extra y ticks={\nbavg}, extra y tick labels={\nbavg}, extra y tick style={major tick length=0pt},
  xlabel={first byte of the nonce}, ylabel={blocks per bucket}]
\addplot[ybar interval, fill=barblue!30, draw=barblue!75] coordinates {
(0,1297) (2,1280) (4,1279) (6,1351) (8,1203) (10,204) (12,224) (14,207) (16,213) (18,528) (20,1539) (22,1484)
(24,1505) (26,1539) (28,1349) (30,1077) (32,1128) (34,1126) (36,1174) (38,1006) (40,874) (42,835) (44,925) (46,901)
(48,817) (50,836) (52,764) (54,807) (56,810) (58,419) (60,191) (62,236) (64,220) (66,246) (68,207) (70,258)
(72,236) (74,217) (76,209) (78,229) (80,215) (82,226) (84,190) (86,205) (88,228) (90,208) (92,218) (94,250)
(96,222) (98,225) (100,230) (102,230) (104,216) (106,197) (108,206) (110,251) (112,210) (114,220) (116,223) (118,217)
(120,205) (122,195) (124,231) (126,202) (128,188) (130,198) (132,211) (134,217) (136,245) (138,191) (140,213) (142,209)
(144,240) (146,228) (148,208) (150,220) (152,207) (154,222) (156,212) (158,212) (160,245) (162,249) (164,222) (166,197)
(168,208) (170,218) (172,218) (174,223) (176,231) (178,200) (180,202) (182,210) (184,221) (186,230) (188,215) (190,238)
(192,195) (194,219) (196,211) (198,209) (200,227) (202,201) (204,204) (206,198) (208,224) (210,237) (212,224) (214,210)
(216,221) (218,210) (220,189) (222,207) (224,224) (226,214) (228,201) (230,230) (232,226) (234,232) (236,206) (238,207)
(240,197) (242,212) (244,217) (246,254) (248,219) (250,223) (252,224) (254,210) (256,0)
};
\draw[dashed] (axis cs:0,\nbavg) -- (axis cs:256,\nbavg);
\draw[line width=0.4pt] (axis cs:0,\nbavg) -- ++(-0.22em,0);
\node[anchor=south east, inner sep=0pt, font=\small] at ([xshift=-3pt, yshift=5pt]axis cs:256,\nbavg) {Non-excess average};
\draw[line width=0.4pt] (xticklabel cs:0,2pt) -- (xticklabel cs:0,4.5pt) -- (xticklabel cs:0.0390625,4.5pt) -- (xticklabel cs:0.0390625,2pt);
\draw[line width=0.4pt] (xticklabel cs:0.0703125,2pt) -- (xticklabel cs:0.0703125,4.5pt) -- (xticklabel cs:0.234375,4.5pt) -- (xticklabel cs:0.234375,2pt);
\node[anchor=\nbanchora, inner sep=0pt, font=\small, align=\nbaligna] at (xticklabel cs:\nbposa,6.5pt) {excess\\[-2pt]0--9};
\node[anchor=\nbanchorb, inner sep=0pt, font=\small, align=\nbalignb] at (xticklabel cs:\nbposb,6.5pt) {excess\\[-2pt]18--59};
\end{axis}
\end{tikzpicture}
}
\caption[Nonce LSB]{Histogram of the first byte of the nonces of the first 50,000 Bitcoin blocks.
128 buckets, two adjacent byte values per bucket. 26 buckets show an excess.
The average per non-excess bucket is 217.1 blocks.
A uniform distribution is expected for blocks produced by the standard Bitcoin client.
}\label{fig:nonce-lsb1}
\end{figure}

%% file: figures/nonce-excess.tex
\begin{figure}[!htbp]
\centering
\resizebox{0.85\textwidth}{!}{
\definecolor{ncstd}{RGB}{64,110,160}%
\definecolor{ncestfill}{RGB}{190,190,190}\definecolor{ncestedge}{RGB}{134,134,134}%
\definecolor{ncexcfill}{RGB}{231,206,150}\definecolor{ncexcedge}{RGB}{190,152,84}%
\edef\ncxlab{\the\dimexpr 8pt+1em\relax}%
\def\ncavg{217.1}%
\begin{tikzpicture}
\begin{axis}[scale only axis, width=\dimexpr\linewidth-5.8em\relax, height=4.6cm, xmin=0, xmax=256, ymin=0, ymax=1600,
  xtick distance=32, minor x tick num=3, ytick distance=400, xlabel near ticks, ylabel near ticks, clip=false,
  xtick pos=bottom,
  xlabel style={at={(ticklabel cs:0.5,\ncxlab)}},
  extra y ticks={\ncavg}, extra y tick labels={\ncavg}, extra y tick style={major tick length=0pt},
  legend pos=north east, legend cell align=left, legend style={draw=none, fill=none, font=\small},
  legend image code/.code={\path[#1, line width=0.4pt] (0pt,-2.5pt) rectangle (9pt,4.5pt);},
  xlabel={first byte of the nonce}, ylabel={blocks per bucket}]
\addlegendimage{fill=ncstd!30, draw=ncstd!75}\addlegendentry{Standard miner}
\addlegendimage{fill=ncestfill, draw=ncestedge}\addlegendentry{Standard miner (est.)}
\addlegendimage{fill=ncexcfill, draw=ncexcedge}\addlegendentry{Satoshi excess (est.)}
\addplot[ybar interval, forget plot, fill=ncstd!30, draw=ncstd!75] coordinates {
(10,204) (12,224) (14,207) (16,213) (18,0)
};
\addplot[ybar interval, forget plot, fill=ncstd!30, draw=ncstd!75] coordinates {
(60,191) (62,236) (64,220) (66,246) (68,207) (70,258) (72,236) (74,217) (76,209) (78,229) (80,215) (82,226)
(84,190) (86,205) (88,228) (90,208) (92,218) (94,250) (96,222) (98,225) (100,230) (102,230) (104,216) (106,197)
(108,206) (110,251) (112,210) (114,220) (116,223) (118,217) (120,205) (122,195) (124,231) (126,202) (128,188) (130,198)
(132,211) (134,217) (136,245) (138,191) (140,213) (142,209) (144,240) (146,228) (148,208) (150,220) (152,207) (154,222)
(156,212) (158,212) (160,245) (162,249) (164,222) (166,197) (168,208) (170,218) (172,218) (174,223) (176,231) (178,200)
(180,202) (182,210) (184,221) (186,230) (188,215) (190,238) (192,195) (194,219) (196,211) (198,209) (200,227) (202,201)
(204,204) (206,198) (208,224) (210,237) (212,224) (214,210) (216,221) (218,210) (220,189) (222,207) (224,224) (226,214)
(228,201) (230,230) (232,226) (234,232) (236,206) (238,207) (240,197) (242,212) (244,217) (246,254) (248,219) (250,223)
(252,224) (254,210) (256,0)
};
\addplot[ybar interval, forget plot, fill=ncexcfill, draw=ncexcedge] coordinates {
(0,1297) (2,1280) (4,1279) (6,1351) (8,1203) (10,0)
};
\addplot[ybar interval, forget plot, fill=ncexcfill, draw=ncexcedge] coordinates {
(18,528) (20,1539) (22,1484) (24,1505) (26,1539) (28,1349) (30,1077) (32,1128) (34,1126) (36,1174) (38,1006) (40,874)
(42,835) (44,925) (46,901) (48,817) (50,836) (52,764) (54,807) (56,810) (58,419) (60,0)
};
\addplot[ybar interval, forget plot, fill=ncestfill, draw=ncestedge] coordinates {
(0,\ncavg) (2,\ncavg) (4,\ncavg) (6,\ncavg) (8,\ncavg) (10,0)
};
\addplot[ybar interval, forget plot, fill=ncestfill, draw=ncestedge] coordinates {
(18,\ncavg) (20,\ncavg) (22,\ncavg) (24,\ncavg) (26,\ncavg) (28,\ncavg) (30,\ncavg) (32,\ncavg) (34,\ncavg) (36,\ncavg) (38,\ncavg) (40,\ncavg)
(42,\ncavg) (44,\ncavg) (46,\ncavg) (48,\ncavg) (50,\ncavg) (52,\ncavg) (54,\ncavg) (56,\ncavg) (58,\ncavg) (60,0)
};
\draw[dashed, semithick] (axis cs:0,\ncavg) -- (axis cs:10,\ncavg);
\draw[dashed, semithick] (axis cs:18,\ncavg) -- (axis cs:60,\ncavg);
\draw[line width=0.4pt] (axis cs:0,\ncavg) -- ++(-0.22em,0);
\draw[line width=0.4pt] (rel axis cs:0,1) -- ++(0,0.3em) node[anchor=south, inner sep=2pt] {$0$};
\draw[line width=0.4pt] (rel axis cs:0.25,1) -- ++(0,0.3em) node[anchor=south, inner sep=2pt] {$2^{30}$};
\draw[line width=0.4pt] (rel axis cs:0.5,1) -- ++(0,0.3em) node[anchor=south, inner sep=2pt] {$2^{31}$};
\draw[line width=0.4pt] (rel axis cs:0.75,1) -- ++(0,0.3em) node[anchor=south, inner sep=2pt] {$3\cdot 2^{30}$};
\draw[line width=0.4pt] (rel axis cs:1,1) -- ++(0,0.3em) node[anchor=south, inner sep=2pt] {$2^{32}$};
\node[anchor=south, inner sep=0pt] at ([yshift=1.85em]rel axis cs:0.5,1) {nonce as a big-endian number};
\draw[line width=0.4pt] (xticklabel cs:0,2pt) -- (xticklabel cs:0,7pt);
\draw[line width=0.4pt] (xticklabel cs:0.03814697,2pt) -- (xticklabel cs:0.03814697,7pt);
\draw[line width=0.4pt] (xticklabel cs:0.07629395,2pt) -- (xticklabel cs:0.07629395,7pt);
\draw[line width=0.4pt] (xticklabel cs:0.11444092,2pt) -- (xticklabel cs:0.11444092,7pt);
\draw[line width=0.4pt] (xticklabel cs:0.15258789,2pt) -- (xticklabel cs:0.15258789,7pt);
\draw[line width=0.4pt] (xticklabel cs:0.19073486,2pt) -- (xticklabel cs:0.19073486,7pt);
\draw[line width=0.4pt] (xticklabel cs:0.22888184,2pt) -- (xticklabel cs:0.22888184,7pt);
\draw[line width=0.4pt, densely dashed] (xticklabel cs:0,4.5pt) -- (xticklabel cs:0.03814697,4.5pt);
\draw[line width=0.4pt, densely dashed] (xticklabel cs:0.07629395,4.5pt) -- (xticklabel cs:0.11444092,4.5pt);
\draw[line width=0.4pt, densely dashed] (xticklabel cs:0.11444092,4.5pt) -- (xticklabel cs:0.15258789,4.5pt);
\draw[line width=0.4pt, densely dashed] (xticklabel cs:0.15258789,4.5pt) -- (xticklabel cs:0.19073486,4.5pt);
\draw[line width=0.4pt, densely dashed] (xticklabel cs:0.19073486,4.5pt) -- (xticklabel cs:0.22888184,4.5pt);
\node[anchor=north, inner sep=0pt, font=\small] at (xticklabel cs:0.01907349,9pt) {0};
\node[anchor=north, inner sep=0pt, font=\small] at (xticklabel cs:0.09536743,9pt) {2};
\node[anchor=north, inner sep=0pt, font=\small] at (xticklabel cs:0.1335144,9pt) {3};
\node[anchor=north, inner sep=0pt, font=\small] at (xticklabel cs:0.17166138,9pt) {4};
\node[anchor=north, inner sep=0pt, font=\small] at (xticklabel cs:0.20980835,9pt) {5};
\node[anchor=north east, inner sep=0pt, font=\small] at ([xshift=-0.6em]xticklabel cs:0,9pt) {chunk};
\end{axis}
\end{tikzpicture}
}
\caption[Nonce Satoshi excess]{Estimated Satoshi excess.
The average count taken from only the non-excess buckets is extrapolated to the buckets with excess.
In those buckets,
the part below the average is the estimated share of standard miners (gray)
and the part above it is the estimated share of Satoshi (the Satoshi excess, yellow).
Over all buckets the Satoshi excess sums to \num{22207.7} blocks (out of 50,000 total).}
\label{fig:nonceexcess}
\end{figure}

%% file: figures/hist-1.tex
\begin{figure}[!htbp]
\centering
\resizebox{0.85\textwidth}{!}{
\begin{tikzpicture}
\begin{axis}[scale only axis, width=\dimexpr\linewidth-5.4em\relax, height=4.6cm, xmin=0, xmax=1800, ymin=0, ymax=350,
  xtick distance=300, minor x tick num=4, xlabel near ticks, ylabel near ticks,
  xlabel={interval between consecutive Satoshi blocks (s)}, ylabel={intervals per 30-s bucket}]
\addplot[ybar interval, fill=barblue!30, draw=barblue!75] coordinates {
(0,0) (30,0) (60,0) (90,0) (120,0) (150,0) (180,0) (210,0) (240,0) (270,0)
(300,37) (330,134) (360,188) (390,202) (420,227) (450,237) (480,294) (510,275) (540,267) (570,251)
(600,283) (630,261) (660,284) (690,255) (720,284) (750,261) (780,269) (810,278) (840,257) (870,292)
(900,266) (930,258) (960,290) (990,260) (1020,281) (1050,256) (1080,241) (1110,257) (1140,285) (1170,293)
(1200,266) (1230,253) (1260,283) (1290,270) (1320,268) (1350,297) (1380,274) (1410,271) (1440,281) (1470,270)
(1500,228) (1530,159) (1560,89) (1590,44) (1620,28) (1650,16) (1680,17) (1710,9) (1740,3) (1770,0)
(1800,0)
};
\draw[dashed] (axis cs:312,0) -- (axis cs:312,350);
\node[anchor=north east, inner sep=0pt, font=\small, align=right] at ([xshift=-3pt, yshift=-7pt]axis cs:312,350) {312\,s\\floor};
\end{axis}
\end{tikzpicture}
}
\caption{Timestamp difference between consecutive Satoshi blocks during era 1, in 30-s buckets from 0 to 30 minutes.
The figure shows 10,849 intervals, the shortest being 312\,s; 106 intervals of 30 minutes or more are not shown.
The mean of the 10,849 intervals shown is 966.42\,s.}
\label{fig:satoshi-blocktimes}
\end{figure}
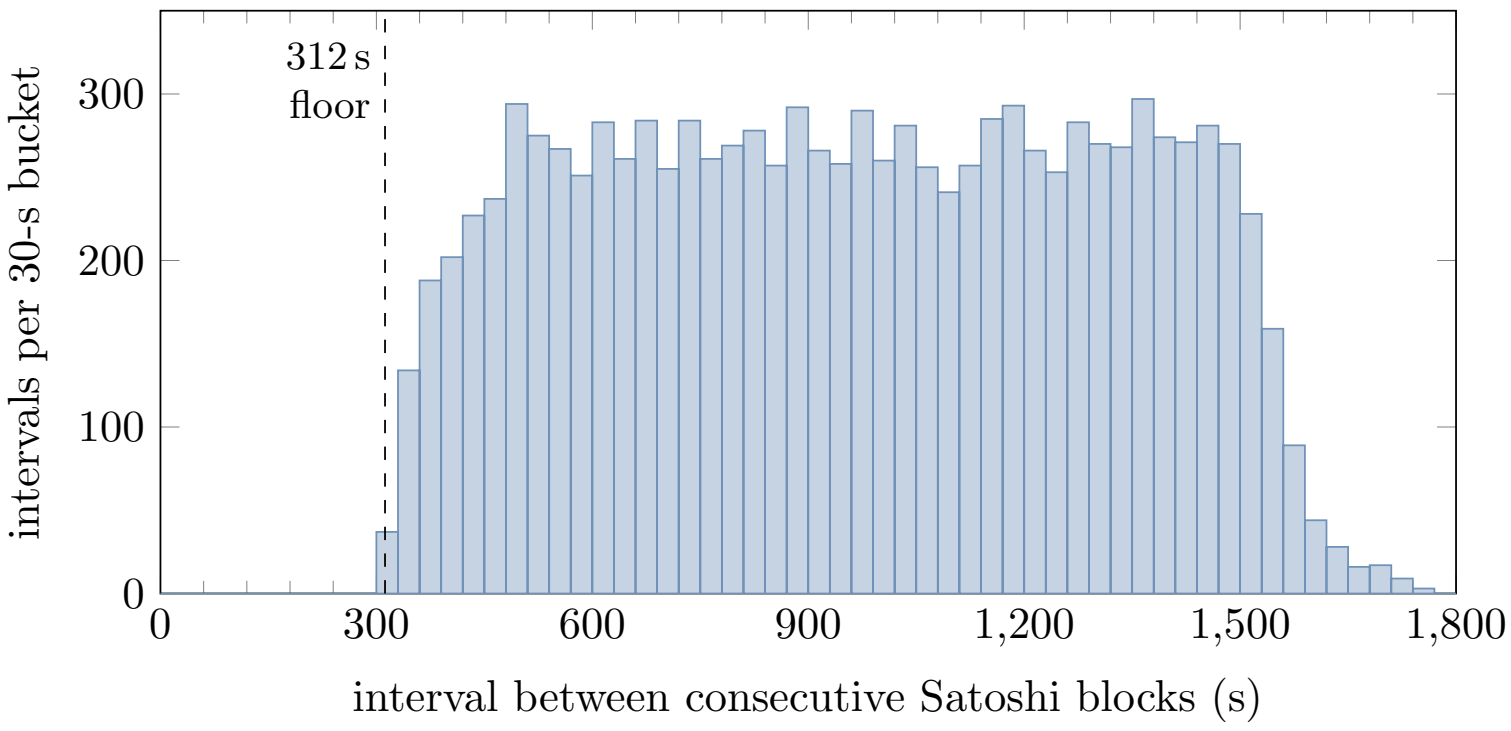

%% file: figures/density.tex
\begin{figure}[!htbp]
\centering
\resizebox{0.85\textwidth}{!}{


\definecolor{densrise}{RGB}{179,206,231}%
\definecolor{densflat}{RGB}{200,231,213}%
\definecolor{densdecay}{RGB}{228,202,162}%

\colorlet{densdrop}{black}%
\colorlet{densdroptext}{black}%
\begin{tikzpicture}
\begin{axis}[scale only axis, width=\dimexpr\linewidth-5.6em\relax, height=5cm, xmin=0, xmax=14, ymin=0, ymax=0.14,
  axis on top, xtick distance=2, ytick={0,0.025,0.05,0.075,0.1}, scaled y ticks=false,
  yticklabel style={/pgf/number format/fixed, /pgf/number format/fixed zerofill, /pgf/number format/precision=3},
  xlabel near ticks, ylabel near ticks, xlabel={$z$}, ylabel={probability density},
  legend columns=3, legend cell align=left,
  legend style={at={(0,1.03)}, anchor=south west, draw=none, fill=none, inner sep=0pt, font=\small,
    /tikz/every even column/.append style={column sep=1em}},
  legend image code/.code={\fill[#1] (0pt,-4pt) rectangle (8pt,4pt);},
  declare function={densf(\z) = (exp(-2*max(\z-10,0)) - exp(-2*\z))/10;}]
\addplot[draw=none, fill=densrise, domain=0:1.4979, samples=41] {densf(x)} \closedcycle;
\addlegendentry{rising}
\addplot[draw=none, fill=densflat, domain=1.4979:10, samples=171] {densf(x)} \closedcycle;
\addlegendentry{approx.\ plateau}
\addplot[draw=none, fill=densdecay, domain=10:14, samples=81] {densf(x)} \closedcycle;
\addlegendentry{decay}
\draw[dotted, gray] (axis cs:0,0.1) -- (axis cs:14,0.1);
\draw[dashed] (axis cs:1.4979,0) -- (axis cs:1.4979,0.14);
\draw[dashed] (axis cs:10,0) -- (axis cs:10,0.14);
\draw[dotted, thick, densdrop] (axis cs:11.4979,0) -- (axis cs:11.4979,0.14);
\addplot[very thick, black, line join=round, forget plot, domain=0:14, samples=281] {densf(x)};
\fill (axis cs:1.4979,0.095) circle[radius=1.7pt] (axis cs:10,0.1) circle[radius=1.7pt] (axis cs:11.4979,0.005) circle[radius=1.7pt];
\node[anchor=north west, inner sep=0pt, font=\footnotesize, align=left] at ([xshift=3pt, yshift=-6pt]axis cs:1.4979,0.14)
  {\strut 95\% of plateau height\\$z = 1.498$};
\node[anchor=north east, inner sep=0pt, font=\footnotesize, align=right] at ([xshift=-3pt, yshift=-6pt]axis cs:10,0.14)
  {\strut decay begins\\$z = W = 10$};
\node[anchor=west, inner sep=0pt, font=\footnotesize, align=left, text=densdroptext] at ([xshift=3pt]axis cs:11.4979,0.037)
  {95\% drop\\from peak\\$z = 11.498$};
\end{axis}
\end{tikzpicture}
}
\caption{The density of a uniform start time plus an independent exponential wait with rate 2,
$Z = \mathrm{U}(0,10) + \mathrm{Exp}(2)$.
Three distinct phases are marked.
The 95\% refers to the height of the density, not to the cumulative probability.}\label{fig:densityfunc}
\end{figure}
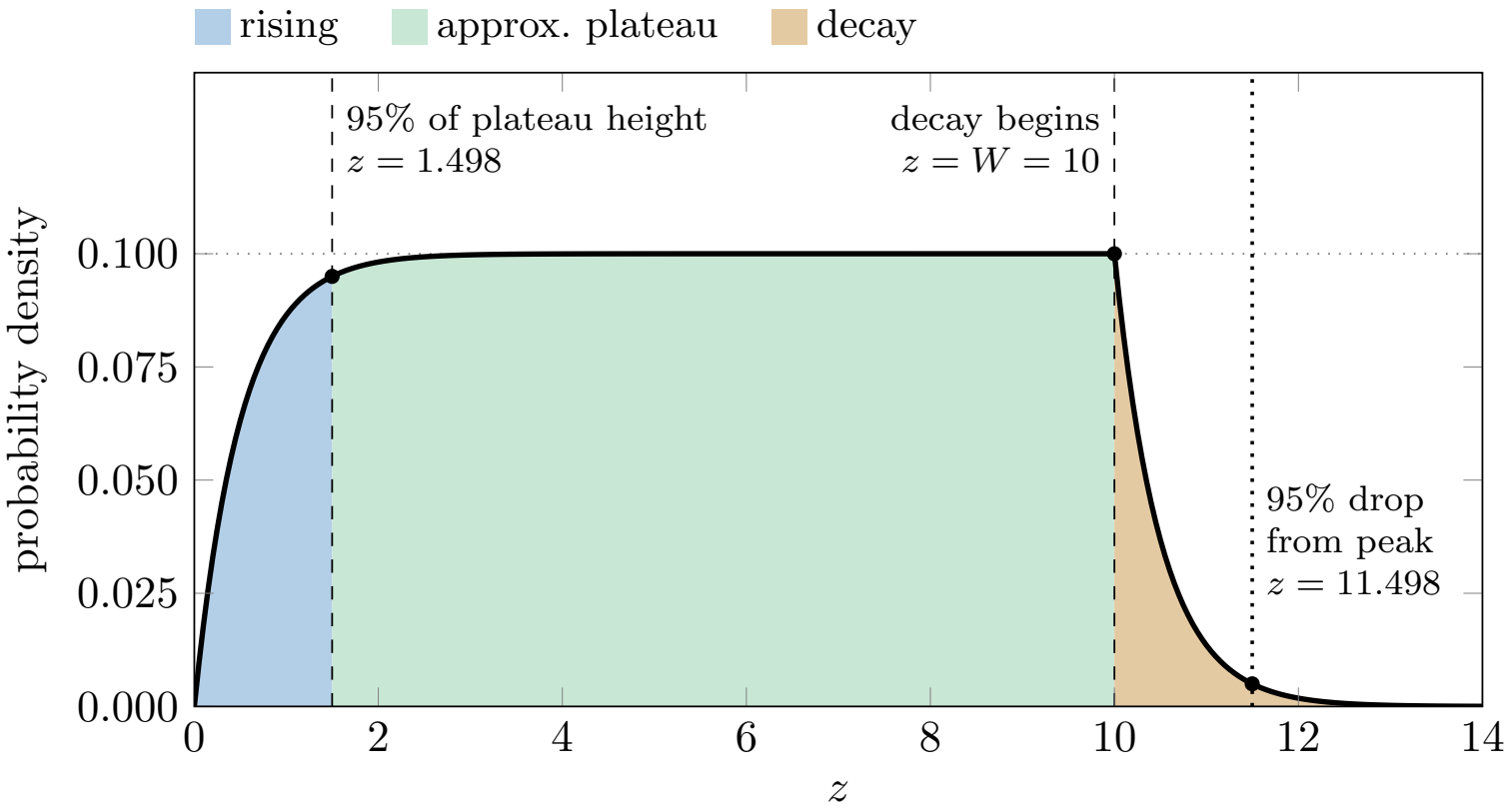

%% file: figures/hist-2.tex
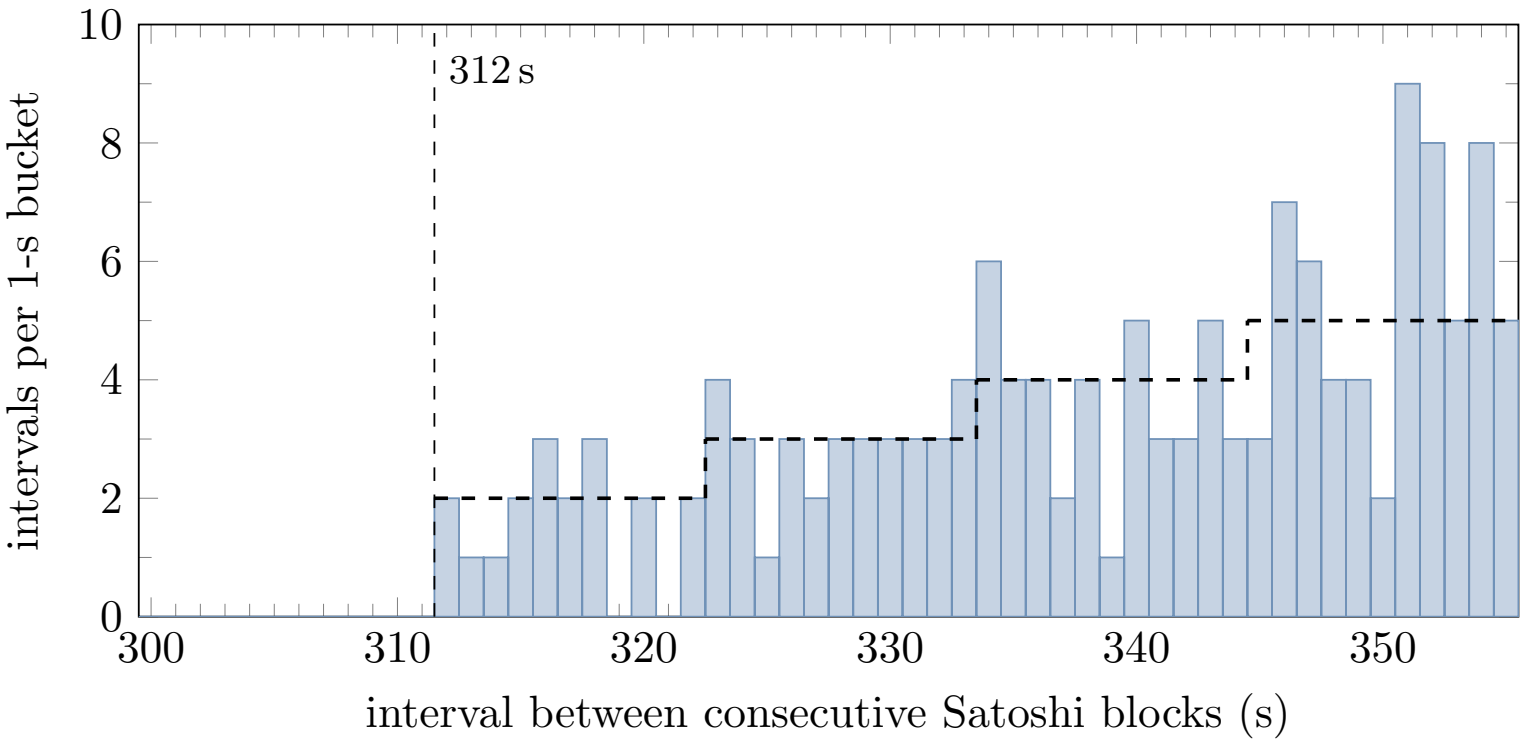
\begin{figure}[!htbp]
\centering
\resizebox{0.85\textwidth}{!}{
\edef\gapszoomwidth{\the\dimexpr\linewidth-4.0em\relax}%
\edef\gapszoombar{\the\dimexpr\gapszoomwidth/56\relax}%
\begin{tikzpicture}
\begin{axis}[scale only axis, width=\gapszoomwidth, height=4.6cm, xmin=299.5, xmax=355.5, ymin=0, ymax=10,
  xtick distance=10, minor x tick num=9, ytick distance=2, minor y tick num=1, xlabel near ticks, ylabel near ticks,
  xlabel={interval between consecutive Satoshi blocks (s)}, ylabel={intervals per 1-s bucket}]
\addplot[ybar, bar width=\gapszoombar, fill=barblue!30, draw=barblue!75] coordinates {
(300,0) (301,0) (302,0) (303,0) (304,0) (305,0) (306,0) (307,0) (308,0) (309,0) (310,0) (311,0)
(312,2) (313,1) (314,1) (315,2) (316,3) (317,2) (318,3) (319,0) (320,2) (321,0) (322,2) (323,4)
(324,3) (325,1) (326,3) (327,2) (328,3) (329,3) (330,3) (331,3) (332,3) (333,4) (334,6) (335,4)
(336,4) (337,2) (338,4) (339,1) (340,5) (341,3) (342,3) (343,5) (344,3) (345,3) (346,7) (347,6)
(348,4) (349,4) (350,2) (351,9) (352,8) (353,5) (354,8) (355,5)
};
\draw[dashed] (axis cs:311.5,0) -- (axis cs:311.5,10);
\node[anchor=north west, inner sep=0pt, font=\small] at ([xshift=3pt, yshift=-7pt]axis cs:311.5,10) {312\,s};
\draw[dashed, thick] (axis cs:311.5,2) -- (axis cs:322.5,2)   (axis cs:322.5,2) -- (axis cs:322.5,3)
                     (axis cs:322.5,3) -- (axis cs:333.5,3)   (axis cs:333.5,3) -- (axis cs:333.5,4)
                     (axis cs:333.5,4) -- (axis cs:344.5,4)   (axis cs:344.5,4) -- (axis cs:344.5,5)
                     (axis cs:344.5,5) -- (axis cs:355.5,5);
\end{axis}
\end{tikzpicture}
}
\caption{Timestamp difference between consecutive Satoshi blocks during era 1, in 1-s buckets near 300\,s.
The floor is 312\,s with steps roughly every 11--12\,s.}
\label{fig:hist-2}
\end{figure}

%% file: figures/hist-fitted.tex
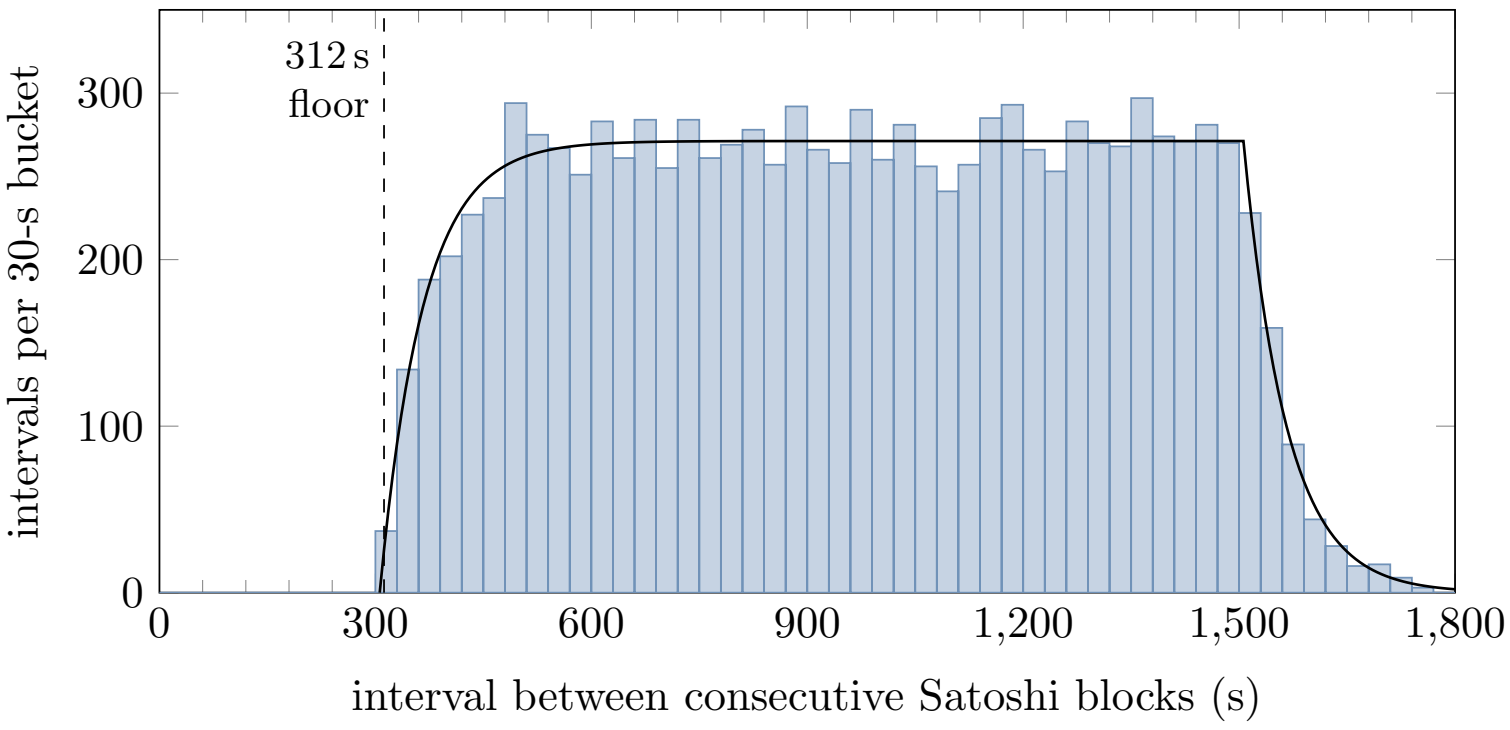
\begin{figure}[!htbp]
\centering
\resizebox{0.85\textwidth}{!}{
\begin{tikzpicture}
\begin{axis}[scale only axis, width=\dimexpr\linewidth-5.4em\relax, height=4.6cm, xmin=0, xmax=1800, ymin=0, ymax=350,
  xtick distance=300, minor x tick num=4, xlabel near ticks, ylabel near ticks,
  xlabel={interval between consecutive Satoshi blocks (s)}, ylabel={intervals per 30-s bucket},
  declare function={
    gapsc = 306;       
    gapsw = 1200;      
    gapstau = 60;     
    gapsn = 10849;    
    gapsfit(\x) = gapsn*30/gapsw*(exp(-max(\x-gapsc-gapsw,0)/gapstau) - exp(-(\x-gapsc)/gapstau));
  }]
\addplot[ybar interval, fill=barblue!30, draw=barblue!75] coordinates {
(0,0) (30,0) (60,0) (90,0) (120,0) (150,0) (180,0) (210,0) (240,0) (270,0)
(300,37) (330,134) (360,188) (390,202) (420,227) (450,237) (480,294) (510,275) (540,267) (570,251)
(600,283) (630,261) (660,284) (690,255) (720,284) (750,261) (780,269) (810,278) (840,257) (870,292)
(900,266) (930,258) (960,290) (990,260) (1020,281) (1050,256) (1080,241) (1110,257) (1140,285) (1170,293)
(1200,266) (1230,253) (1260,283) (1290,270) (1320,268) (1350,297) (1380,274) (1410,271) (1440,281) (1470,270)
(1500,228) (1530,159) (1560,89) (1590,44) (1620,28) (1650,16) (1680,17) (1710,9) (1740,3) (1770,0)
(1800,0)
};
\addplot[semithick, black, domain=gapsc:1800, samples=250] {gapsfit(x)};
\draw[dashed] (axis cs:312,0) -- (axis cs:312,350);
\node[anchor=north east, inner sep=0pt, font=\small, align=right] at ([xshift=-3pt, yshift=-7pt]axis cs:312,350) {312\,s\\floor};
\end{axis}
\end{tikzpicture}
}
\caption{Timestamp difference between consecutive Satoshi blocks during era 1, in 30-s buckets from 0 to 30 minutes.
Fitted with the density function of $306 + \mathrm{U}(0,1200) + \mathrm{Exp}(1/60)$ seconds, scaled to the sample size.}\label{fig:hist-fitted}
\end{figure}

%% file: figures/table-settings.tex
\begin{table}[!htbp]
  \centering
  \begin{tabular}{lcrrrrrrr}
  \hline
  Era,  & active & const. & var. & difficulty & mean  & mean  & exp.    & exp. \\
  epoch & units  & wait   & wait &            & burst & block & avg.    & avg. \\
        &        &        &      &            & time  & time  & blocks  & hash- \\
        &        &        &      &            &       &       & per day & rate \\
        &        & min    & min  &            & min   & min   &         & MH/s \\
  \hline
  1 & 5 & 5 & 20 & 1\phantom{.00} & 1.00 & 16.10 & 89.4 & 4.4 \\
  \lighthline
  \multirow{3}{*}{2} & 5 & \multirow{3}{*}{5} & \multirow{3}{*}{40} & \multirow{3}{*}{1\phantom{.00}} & 1.00 & 26.10 & 55.2 & 2.7 \\
    & 4 & & & & 1.25 & 26.35 & 54.6 & 2.7 \\
    & 3 & & & & 1.67 & 26.77 & 53.8 & 2.7 \\
  \lighthline
  \multirow{2}{*}{3} & 3 & \multirow{2}{*}{5} & \multirow{2}{*}{115} & \multirow{2}{*}{1\phantom{.00}} & 1.67 & 64.27 & 22.4 & 1.1 \\
    & 2 & & & & 2.50 & 65.10 & 22.1 & 1.1 \\
  \lighthline
  4 & 2 & 5 & 80 & 1\phantom{.00} & 2.50 & 47.60 & 30.3 & 1.5 \\
  \lighthline
  E16 & \multirow{11}{*}{2} & \multirow{11}{*}{5} & \multirow{11}{*}{80} & 1.18 & 2.96 & 48.06 & 30.0 & 1.8 \\
  E17 &  &  &  & 1.31 & 3.26 & 48.36 & 29.8 & 1.9 \\
  E18 &  &  &  & 1.34 & 3.36 & 48.46 & 29.7 & 2.0 \\
  E19 &  &  &  & 1.82 & 4.55 & 49.65 & 29.0 & 2.6 \\
  E20 &  &  &  & 2.53 & 6.32 & 51.42 & 28.0 & 3.5 \\
  E21 &  &  &  & 3.78 & 9.45 & 54.55 & 26.4 & 5.0 \\
  E22 &  &  &  & 4.53 & 11.33 & 56.43 & 25.5 & 5.7 \\
  E23 &  &  &  & 4.57 & 11.41 & 56.51 & 25.5 & 5.8 \\
  E24 &  &  &  & 6.09 & 15.21 & 60.31 & 23.9 & 7.2 \\
  E25 &  &  &  & 7.82 & 19.55 & 64.65 & 22.3 & 8.7 \\
  E26 &  &  &  & 11.46 & 28.66 & 73.76 & 19.5 & 11.1 \\
  \hline
  \end{tabular}
  \caption{Wait settings per era and the block output the model implies.
  }
  \label{tab:waitsettings}
\end{table}

%% file: figures/combtoy.tex
\begin{figure}[!htbp]
\centering
\definecolor{combblue}{RGB}{42,120,214}
\definecolor{solorange}{RGB}{194,87,12}
\definecolor{cellline}{RGB}{170,169,164}
\definecolor{inktwo}{RGB}{82,81,78}
\sbox0{\scriptsize thread 0}%
\edef\combcellw{\the\dimexpr(\linewidth-2\wd0)*10/216\relax}%
\edef\combcellh{\the\dimexpr\combcellw*87/100\relax}%
\begin{tikzpicture}[x=\combcellw, y=\combcellh, >=stealth,
    every node/.style={font=\scriptsize, inner sep=0pt, outer sep=0pt}]
  \def\wgap{0.9}
  \fill[combblue!20] (2,0) rectangle (3,4);                                  
  \foreach \wv in {0,1} {
    \pgfmathsetmacro{\xo}{\wv*(10+\wgap)}
    \foreach \slt in {0,...,3} {
      \pgfmathtruncatemacro{\thr}{4*\wv+\slt}
      \foreach \stp in {0,...,9} {
        \pgfmathtruncatemacro{\non}{10*\thr+\stp}
        \draw[cellline, line width=0.3pt] (\xo+\stp,\slt) rectangle ++(1,1);
        \node[text=inktwo] at (\xo+\stp+0.5,\slt+0.5) {\non};
      }
      \ifnum\wv=0 \node[anchor=east] at (-0.35,\slt+0.5) {thread \thr};
      \else       \node[anchor=west] at (\xo+10.35,\slt+0.5) {thread \thr}; \fi
    }
    \foreach \stp in {0,...,9} {
      \pgfmathtruncatemacro{\tme}{10*\wv+\stp}
      \node at (\xo+\stp+0.5,-0.55) {\tme};
    }
  }
  \node[anchor=east] at (-0.35,-0.55) {time $t$};
  \draw[->, inktwo, line width=0.5pt] (0,-1.25) -- (21.6,-1.25);
  \foreach \non/\lab in {31/1st, 8/2nd, 62/3rd, 45/4th} {
    \pgfmathtruncatemacro{\thr}{div(\non,10)}                                
    \pgfmathtruncatemacro{\stp}{mod(\non,10)}                                
    \pgfmathtruncatemacro{\wv}{div(\thr,4)}                                  
    \pgfmathtruncatemacro{\slt}{mod(\thr,4)}                                 
    \pgfmathsetmacro{\xs}{\wv*(10+\wgap)+\stp}
    \fill[solorange] (\xs,\slt) rectangle ++(1,1);
    \node[font=\scriptsize\bfseries, text=white] at (\xs+0.5,\slt+0.5) {\non};
    \fill[solorange] (\xs+0.5,-1.25) circle (1.6pt);
    \node[anchor=north, align=center] at (\xs+0.5,-1.55) {\textbf{\lab}\\[-1pt] nonce \non};
  }
  \draw[inktwo, line width=0.4pt] (2.5,4) -- (2.5,4.45);
  \node[anchor=west] at (2.7,4.5) {one comb: 4 nonces, 10 apart};
  \node[font=\footnotesize, anchor=south west] at (0,5.35) {\textbf{Wave 0} runs first: threads 0--3};
  \node[font=\footnotesize, anchor=south west] at (10+\wgap,5.35) {\textbf{Wave 1} runs second: threads 4--7};
\end{tikzpicture}
\caption{Model of a GPU kernel scan: 8 threads with 10 nonces each, run in 2 waves of 4 threads. Thread $i$ hashes the
nonces $10i$ to $10i+9$ in ascending order.
The four marked solutions are found in the order 31, 8, 62, 45:
within a wave the step time decides, across waves the natural order holds.
}\label{fig:combtoy}
\end{figure}
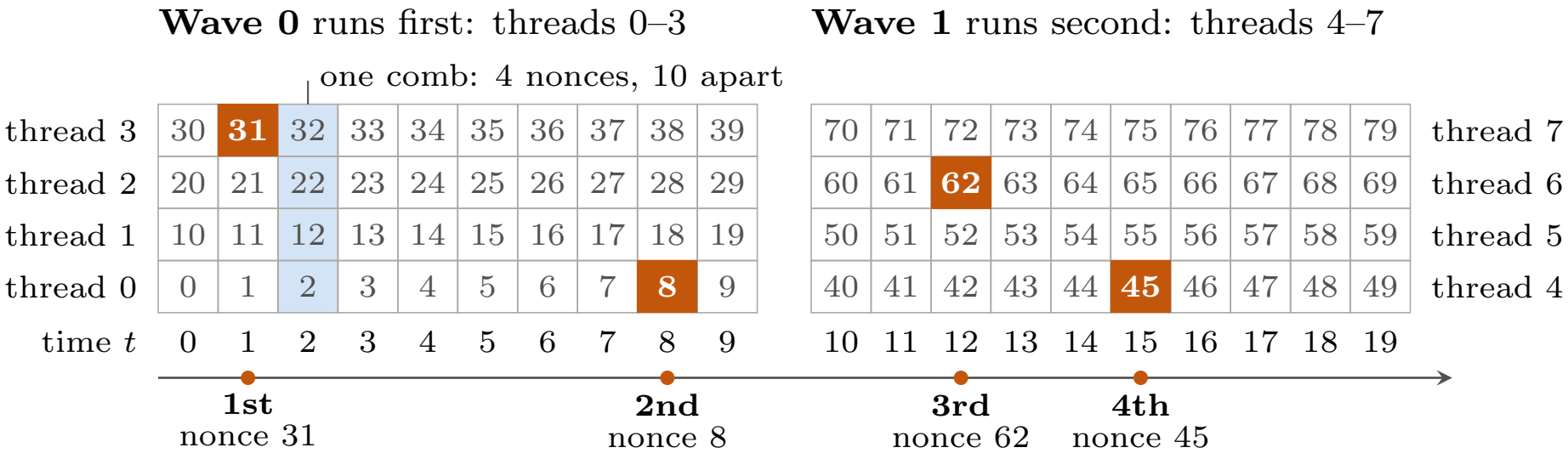

%% file: figures/pairs-scatter.tex
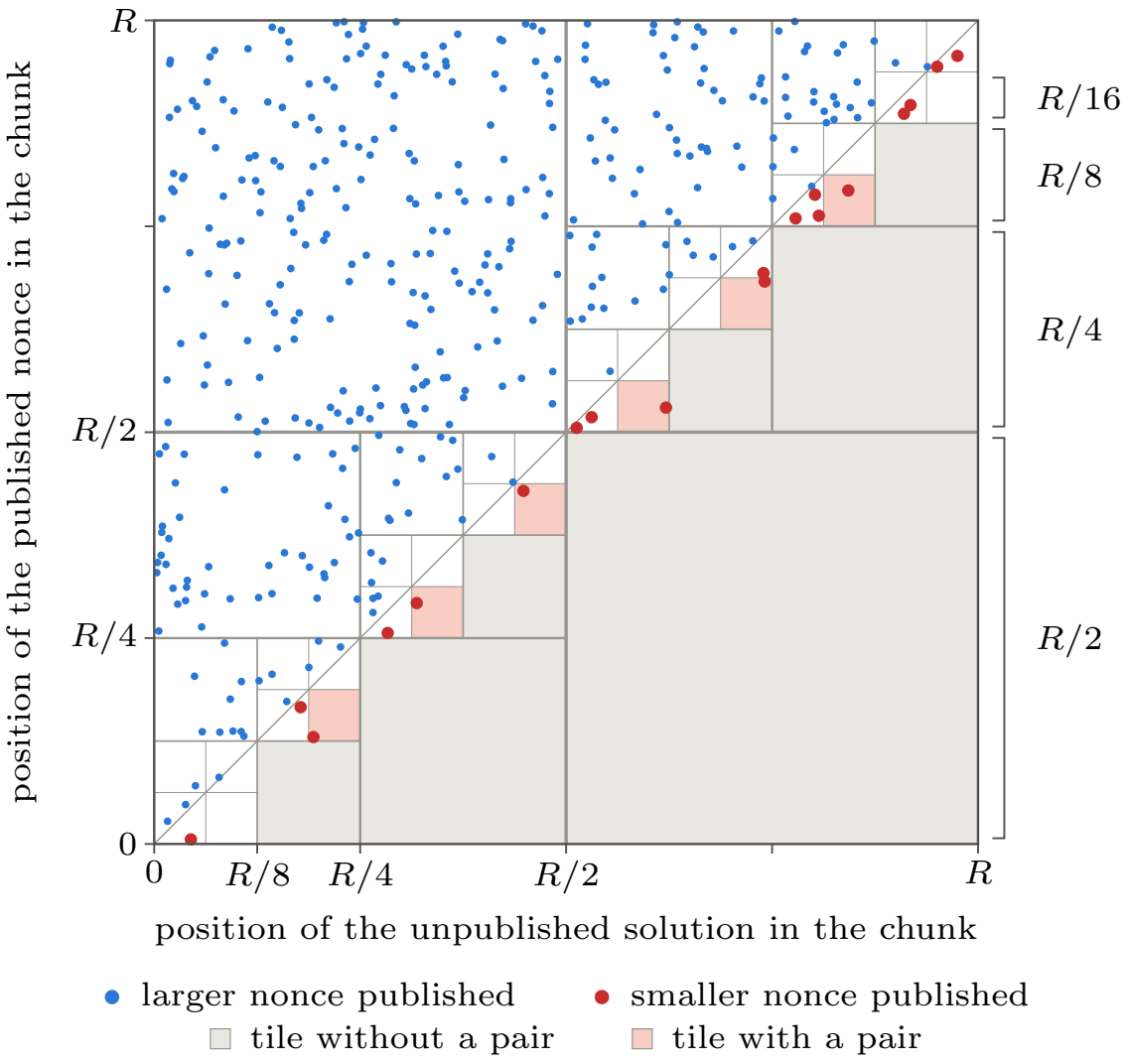
\begin{figure}[!htbp]
\centering
\resizebox{0.70\textwidth}{!}{
\definecolor{pairblue}{RGB}{42,120,214}
\definecolor{pairdotred}{RGB}{200,44,44}
\definecolor{pairink}{RGB}{82,81,78}
\definecolor{pairline}{RGB}{150,149,144}
\definecolor{pairgrey}{RGB}{232,231,226}
\definecolor{pairred}{RGB}{247,205,196}
\def\pairsupper{
0.06460/0.58157, 0.40481/0.71656, 0.24943/0.52356, 0.10203/0.51850, 0.61813/0.95727, 0.00409/0.34178, 0.53058/0.65183, 0.11516/0.83296,%
0.54343/0.68798, 0.45140/0.79454, 0.48348/0.53448, 0.65431/0.71479, 0.75112/0.82241, 0.04647/0.90247, 0.67939/0.91509, 0.36232/0.49014,%
0.21347/0.63764, 0.16996/0.61293, 0.26748/0.85557, 0.53710/0.74019, 0.41377/0.93478, 0.00842/0.35054, 0.22269/0.52334, 0.10515/0.73218,%
0.27262/0.49624, 0.01393/0.48250, 0.76639/0.93144, 0.08372/0.90364, 0.03079/0.39667, 0.87391/0.97491, 0.34754/0.49436, 0.32878/0.52867,%
0.12317/0.80540, 0.01432/0.33952, 0.01846/0.88226, 0.23709/0.37291, 0.07452/0.84535, 0.28045/0.95775, 0.31740/0.77723, 0.31129/0.51054,%
0.31577/0.82949, 0.00994/0.38583, 0.26381/0.31740, 0.30947/0.83843, 0.55336/0.57397, 0.08799/0.72942, 0.40478/0.66925, 0.63524/0.75463,%
0.06619/0.69252, 0.63498/0.99827, 0.31535/0.50929, 0.26179/0.51644, 0.70314/0.98716, 0.75817/0.98716, 0.14537/0.82956, 0.20769/0.82956,%
0.36914/0.82484, 0.31432/0.66957, 0.72666/0.73217, 0.50502/0.63487, 0.10588/0.19723, 0.06778/0.95571, 0.37401/0.39373, 0.23685/0.68286,%
0.30867/0.40178, 0.12795/0.56646, 0.37692/0.78038, 0.51971/0.63749, 0.29129/0.90846, 0.09685/0.89001, 0.06114/0.30376, 0.54582/0.65050,%
0.41640/0.61074, 0.01621/0.02762, 0.18773/0.21441, 0.12848/0.76650, 0.35457/0.94474, 0.00633/0.47372, 0.21669/0.47372, 0.58366/0.65927,%
0.50446/0.73886, 0.16999/0.63568, 0.26207/0.83650, 0.22940/0.55021, 0.40969/0.47038, 0.19779/0.29846, 0.23347/0.95337, 0.03808/0.29548,%
0.35126/0.56600, 0.48377/0.57366, 0.76928/0.88373, 0.83650/0.97045, 0.45984/0.99312, 0.31827/0.71639, 0.17612/0.64489, 0.47431/0.76253,%
0.02569/0.43845, 0.19964/0.86713, 0.55889/0.86713, 0.10884/0.13097, 0.26916/0.55367, 0.25292/0.98938, 0.43247/0.77857, 0.32470/0.46792,%
0.62110/0.72758, 0.58975/0.81905, 0.47966/0.78964, 0.01780/0.37085, 0.42276/0.55580, 0.36477/0.69558, 0.53934/0.92231, 0.11331/0.61122,%
0.13922/0.33816, 0.43275/0.78348, 0.35376/0.95021, 0.25401/0.99726, 0.73706/0.93020, 0.04314/0.71783, 0.75089/0.78372, 0.08536/0.24386,%
0.48376/0.87021, 0.53363/0.92788, 0.39510/0.68208, 0.41308/0.64858, 0.47141/0.65375, 0.20921/0.74025, 0.03652/0.47327, 0.65956/0.79694,%
0.23152/0.39421, 0.35831/0.50937, 0.25021/0.52811, 0.52938/0.85722, 0.54835/0.92485, 0.16095/0.17307, 0.06091/0.55734, 0.02351/0.81412,%
0.27465/0.53227, 0.23270/0.77263, 0.48025/0.91382, 0.28442/0.39537, 0.27707/0.34356, 0.65025/0.83537, 0.70197/0.72531, 0.34503/0.78741,%
0.65993/0.99194, 0.17326/0.46958, 0.31629/0.62992, 0.62497/0.76795, 0.14938/0.60167, 0.36857/0.45516, 0.40581/0.78242, 0.16440/0.95358,%
0.70725/0.84723, 0.13990/0.65596, 0.66324/0.92396, 0.03450/0.80807, 0.47068/0.98735, 0.81326/0.88958, 0.50901/0.75786, 0.21146/0.41062,%
0.79290/0.96881, 0.37747/0.55057, 0.33591/0.64906, 0.06611/0.33676, 0.00956/0.75928, 0.11386/0.96555, 0.12257/0.83588, 0.18841/0.33609,%
0.05954/0.61696, 0.02141/0.79543, 0.15811/0.35360, 0.82941/0.96060, 0.07967/0.13581, 0.22870/0.45608, 0.00309/0.32946, 0.76635/0.90646,%
0.53162/0.72474, 0.12494/0.50067, 0.24823/0.84627, 0.66427/0.84627, 0.89980/0.94850, 0.44592/0.56547, 0.42451/0.83124, 0.25054/0.95970,%
0.13786/0.90089, 0.63399/0.85473, 0.21838/0.91878, 0.47981/0.89912, 0.05832/0.13629, 0.25104/0.80683, 0.07336/0.96349, 0.05159/0.89557,%
0.16584/0.69881, 0.12730/0.19824, 0.48987/0.95278, 0.31486/0.55247, 0.06426/0.92525, 0.58287/0.78957, 0.06667/0.74785, 0.48941/0.69169,%
0.10056/0.69041, 0.12953/0.79180, 0.36988/0.79180, 0.24805/0.37765, 0.43552/0.43939, 0.03604/0.81049, 0.63496/0.83838, 0.52349/0.96988,%
0.17110/0.51728, 0.25738/0.96870, 0.23054/0.99835, 0.01889/0.94741, 0.31685/0.57883, 0.62547/0.86975, 0.60974/0.88592, 0.18379/0.72738,%
0.01690/0.51184, 0.29389/0.43877, 0.01957/0.95158, 0.16505/0.75945, 0.65581/0.96802, 0.47417/0.93294, 0.09563/0.13707, 0.68968/0.90239,%
0.66654/0.98596, 0.16933/0.74264, 0.31029/0.78354, 0.23578/0.98288, 0.02828/0.89208, 0.05760/0.26353, 0.30551/0.52653, 0.15553/0.89446,%
0.24650/0.29739, 0.40156/0.70303, 0.09226/0.29771, 0.17155/0.87339, 0.17804/0.77788, 0.29042/0.86886, 0.73515/0.92305, 0.09235/0.17588,%
0.67056/0.84454, 0.25745/0.71486, 0.22107/0.99705, 0.41985/0.97697, 0.30363/0.53106, 0.78944/0.96218, 0.79810/0.79854, 0.12673/0.29916,%
0.29370/0.99828, 0.28619/0.39302, 0.26558/0.29820, 0.43148/0.72273, 0.19953/0.24648, 0.36178/0.92535, 0.62532/0.69118, 0.19095/0.88219,%
0.55612/0.80823, 0.22114/0.79573, 0.07874/0.08095, 0.28739/0.70469, 0.31050/0.63202, 0.18783/0.51120, 0.27164/0.92271, 0.35566/0.56638,%
0.05003/0.07073, 0.67849/0.71280, 0.33055/0.56116, 0.24001/0.70385, 0.52303/0.95268, 0.23030/0.85044, 0.35064/0.96864, 0.32792/0.95768,%
0.20697/0.32345, 0.82816/0.89826, 0.20584/0.73308, 0.03217/0.60763, 0.71318/0.82181, 0.32590/0.55727, 0.26309/0.35361, 0.93851/0.94377,%
0.08519/0.72740, 0.22825/0.86867, 0.16350/0.97378, 0.39270/0.60347, 0.03812/0.04785, 0.85387/0.88188, 0.46306/0.95017, 0.08012/0.72820,%
0.84483/0.89408, 0.14303/0.20609, 0.55350/0.83297, 0.54756/0.87870, 0.80083/0.91345, 0.40828/0.87287, 0.21868/0.34169, 0.17885/0.77178,%
0.04017/0.32007, 0.37564/0.54194, 0.18805/0.92282, 0.60552/0.98510, 0.00558/0.25856, 0.29810/0.47864, 0.23724/0.51352, 0.64674/0.73167,%
0.08394/0.78650, 0.14608/0.64510, 0.15292/0.67902, 0.08541/0.43002, 0.41844/0.70086, 0.53553/0.82925, 0.33807/0.74490, 0.75158/0.85728,%
0.82527/0.87975, 0.82485/0.90733, 0.34717/0.59761, 0.18881/0.79083, 0.80046/0.90086, 0.20612/0.32804, 0.72691/0.90716, 0.38585/0.67068,%
0.08611/0.65558, 0.77761/0.99874, 0.36847/0.98322, 0.67163/0.84099, 0.35525/0.74389, 0.14326/0.99176, 0.00918/0.37839, 0.22614/0.23917,%
0.09022/0.56054, 0.85334/0.92506, 0.60627/0.99480, 0.31262/0.94099, 0.28810/0.68259, 0.52599/0.99587, 0.26558/0.28104, 0.02396/0.79217,%
0.03929/0.31187, 0.45984/0.63592, 0.27502/0.93451, 0.34289/0.93451, 0.13474/0.51344, 0.32878/0.66546, 0.02856/0.29118, 0.74037/0.90211,%
0.66749/0.94159, 0.77704/0.84322, 0.15442/0.98797, 0.37023/0.68093, 0.35459/0.44615, 0.61810/0.67351, 0.15305/0.82263, 0.19308/0.82263,%
0.30594/0.94622, 0.21405/0.53009, 0.63190/0.97910, 0.42283/0.97537, 0.87062/0.89988, 0.20960/0.92799, 0.04896/0.20367, 0.17981/0.35015,%
0.10646/0.80630, 0.62290/0.93978, 0.43326/0.73168, 0.20079/0.50579, 0.33512/0.71694, 0.24393/0.48040, 0.14298/0.30393, 0.81599/0.87578,%
0.05814/0.86534, 0.47160/0.80929, 0.12577/0.47263, 0.27177/0.30090, 0.53197/0.67707, 0.32983/0.94389, 0.01549/0.56343, 0.45076/0.99576,%
0.01499/0.67358, 0.42366/0.91728, 0.10557/0.13647, 0.59277/0.75294, 0.02288/0.31051%
}
\def\pairslower{
0.91804/0.89723, 0.80203/0.78831, 0.97504/0.95690, 0.28341/0.25622, 0.95044/0.94371, 0.51275/0.50530, 0.53101/0.51820, 0.31867/0.29250,%
0.84253/0.79351, 0.04449/0.00557, 0.17774/0.16611, 0.77857/0.75960, 0.62120/0.52984, 0.44820/0.42874, 0.74106/0.68291, 0.80678/0.76286,%
0.19324/0.12985, 0.91011/0.88663, 0.73954/0.69323%
}
\def\pairswatch#1{\begingroup\fboxsep=0pt\fboxrule=0.25pt\fcolorbox{pairline}{#1}{\rule{0pt}{1.3ex}\hspace{1.3ex}}\endgroup}%
\def\pairkeya{\mbox{\textcolor{pairblue}{$\bullet$}\enspace larger nonce published}\qquad
  \mbox{\textcolor{pairdotred}{$\bullet$}\enspace smaller nonce published}}%
\def\pairkeyb{\mbox{\pairswatch{pairgrey}\enspace tile without a pair}\qquad
  \mbox{\pairswatch{pairred}\enspace tile with a pair}}%
\def\pairylabel{position of the published nonce in the chunk}%
\sbox0{\scriptsize $3R/4$}\sbox2{\scriptsize\pairylabel}\sbox4{\scriptsize sixteenths}%
\edef\pairylab{\the\dimexpr 6.5pt+\wd0\relax}%
\edef\pairgap{\the\dimexpr 1.2em\relax}%
\edef\pairside{\the\dimexpr\linewidth-\pairylab-\ht2-\dp2-\pairgap-\wd4-0.5pt\relax}%
\ifdim\pairside>0.5\linewidth \edef\pairside{\the\dimexpr 0.5\linewidth\relax}\fi
\ifdim\pairside>80mm \edef\pairside{\the\dimexpr 80mm\relax}\fi
\sbox6{\scriptsize\pairkeya}\sbox8{\scriptsize\pairkeyb}%
\edef\pairkeyw{\the\dimexpr\wd6+2pt\relax}%
\ifdim\wd8>\wd6 \edef\pairkeyw{\the\dimexpr\wd8+2pt\relax}\fi
\ifdim\pairkeyw>\linewidth \edef\pairkeyw{\the\dimexpr\linewidth\relax}\fi
\begin{tikzpicture}[x=\pairside, y=\pairside, font=\scriptsize, every node/.style={inner sep=0pt, outer sep=0pt}]
  \fill[pairgrey] (1/2,0) rectangle ++(1/2,1/2);
  \foreach \pj in {0,1} \fill[pairgrey] ({(2*\pj+1)/4},{2*\pj/4}) rectangle ++(1/4,1/4);
  \foreach \pj in {0,...,3} \fill[pairgrey] ({(2*\pj+1)/8},{2*\pj/8}) rectangle ++(1/8,1/8);
  \foreach \pj in {1,2,3,4,5,6} \fill[pairred] ({(2*\pj+1)/16},{2*\pj/16}) rectangle ++(1/16,1/16);
  \foreach \pparts/\pwidth in {2/0.7pt, 4/0.5pt, 8/0.35pt, 16/0.2pt} {
    \pgfmathtruncatemacro{\plast}{\pparts/2-1}
    \foreach \pj in {0,...,\plast}
      \draw[pairline, line width=\pwidth] ({(2*\pj+1)/\pparts},{2*\pj/\pparts}) -- ++(0,2/\pparts)
                                          ({2*\pj/\pparts},{(2*\pj+1)/\pparts}) -- ++(2/\pparts,0);
  }
  \draw[pairline, line width=0.3pt] (0,0) -- (1,1);
  \foreach \px/\py in \pairsupper {\fill[pairblue] (\px,\py) circle[radius=0.8pt];}
  \foreach \px/\py in \pairslower {\fill[pairdotred] (\px,\py) circle[radius=1.3pt];}
  \draw[pairink, line width=0.5pt] (0,0) rectangle (1,1);
  \foreach \ptx/\ptl in {0/{$0$}, 0.25/{$R/4$}, 0.5/{$R/2$}, 0.75/{}, 1/{$R$}} {
    \draw[pairink, line width=0.4pt] (\ptx,0) -- ++(0,-2pt);
    \node[anchor=north] at ([yshift=-3.5pt]\ptx,0) {\ptl};
    \draw[pairink, line width=0.4pt] (0,\ptx) -- ++(-2pt,0);
    \node[anchor=east] at ([xshift=-3.5pt]0,\ptx) {\ptl};
  }
  \draw[pairink, line width=0.4pt] (0.125,0) -- ++(0,-2pt);
  \node[anchor=north] at ([yshift=-3.5pt]0.125,0) {$R/8$};
  \node[rotate=90, anchor=south] at ([xshift=-\pairylab]0,0.5) {\pairylabel};
  \node[anchor=north] at ([yshift=-15pt]0.5,0) {position of the unpublished solution in the chunk};
  \foreach \pylo/\pyhi/\pym/\ptl in {0/0.5/0.25/{$R/2$}, 0.5/0.75/0.625/{$R/4$}, 0.75/0.875/0.8125/{$R/8$},
      0.875/0.9375/0.90625/{$R/16$}} {
    \draw[pairink, line width=0.4pt] ([xshift=3pt, yshift=1.2pt]1,\pylo) -- ++(2.5pt,0) -- ([xshift=5.5pt, yshift=-1.2pt]1,\pyhi) -- ++(-2.5pt,0);
    \node[anchor=base west] at ([xshift=\pairgap, yshift=-2.4pt]1,\pym) {\ptl};
  }
  \node[anchor=north, text width=\pairkeyw, align=center] at ([yshift=-29pt]0.5,0) {\pairkeya\\[0.3ex]\pairkeyb};
\end{tikzpicture}
}
\caption{The 400 same-chunk solution pairs of the difficulty-1 era, one dot per pair.
Dots above/below the diagonal (blue/red) mean the higher/lower nonce of the pair was published.
In 19 cases the lower nonce was published.
}\label{fig:pairscatter}
\end{figure}

%% file: figures/pairs-step.tex
\begin{figure}[t]
\centering
\resizebox{0.85\textwidth}{!}{
\definecolor{pairblue}{RGB}{42,120,214}
\definecolor{pairdotred}{RGB}{200,44,44}
\definecolor{pairink}{RGB}{82,81,78}
\definecolor{pairline}{RGB}{150,149,144}
\def\pairsupper{
0.3694/0.2328, 0.4074/0.4826, 0.3802/0.4400, 0.2956/0.9378, 0.7469/0.9753, 0.5999/0.6408, 0.8507/0.9040, 0.3759/0.8213,%
0.6887/0.5237, 0.0212/0.6344, 0.5340/0.9945, 0.1064/0.6082, 0.3961/0.3002, 0.8453/0.9787, 0.6565/0.9666, 0.2285/0.3278,%
0.2974/0.7297, 0.1358/0.3967, 0.2684/0.3629, 0.1995/0.4233, 0.7355/0.9537, 0.4081/0.5159, 0.5657/0.5804, 0.6517/0.8569,%
0.6188/0.9997, 0.5051/0.6198, 0.2029/0.6935, 0.9613/0.7353, 0.1241/0.5661, 0.3082/0.5759, 0.0382/0.4755, 0.7722/0.9930%
}
\def\pairslower{
0.3073/0.3189, 0.4978/0.7330, 0.0759/0.9353, 0.4288/0.9679, 0.0388/0.8021, 0.0337/0.9825, 0.0889/0.2222, 0.0962/0.4662,%
0.0803/0.8976, 0.0755/0.2594, 0.2246/0.6500, 0.1668/0.2963, 0.8645/0.9856, 0.4519/0.5648, 0.5493/0.9200, 0.4335/0.7843,%
0.1091/0.4640, 0.3437/0.5810, 0.6863/0.9048%
}
\def\pairkey{\scriptsize\renewcommand{\arraystretch}{1.15}%
  \begin{tabular}{@{}l@{\hspace{1.4em}}r@{\hspace{1.2em}}r@{}}
   & above & below\\
  \textcolor{pairblue}{$\bullet$}\enspace larger nonce published & 28 & 4\\
  \textcolor{pairdotred}{$\bullet$}\enspace smaller nonce published & 19 & 0
  \end{tabular}}%
\def\pairylabel{step time of the published nonce}%
\sbox0{\scriptsize 10,000}\sbox2{\scriptsize\pairylabel}\sbox4{\pairkey}%
\edef\pairylab{\the\dimexpr 6.5pt+\wd0\relax}%
\edef\pairgap{\the\dimexpr 1.8em\relax}%
\edef\pairside{\the\dimexpr\linewidth-\pairylab-\ht2-\dp2-\pairgap-\wd4-0.5pt\relax}%
\def\pairkeynode{\node[anchor=north west] at ([xshift=\pairgap]1,1) {\pairkey};}%
\ifdim\pairside<0.4\linewidth
  \edef\pairside{\the\dimexpr 0.45\linewidth\relax}%
  \def\pairkeynode{\node[anchor=north] at ([yshift=-29pt]0.5,0) {\pairkey};}%
\fi
\ifdim\pairside>0.45\linewidth \edef\pairside{\the\dimexpr 0.45\linewidth\relax}\fi
\ifdim\pairside>70mm \edef\pairside{\the\dimexpr 70mm\relax}\fi
\begin{tikzpicture}[x=\pairside, y=\pairside, font=\scriptsize, every node/.style={inner sep=0pt, outer sep=0pt}]
  \draw[pairline, line width=0.3pt] (0,0) -- (1,1);
  \foreach \px/\py in \pairsupper {\fill[pairblue] (\px,\py) circle[radius=1.2pt];}
  \foreach \px/\py in \pairslower {\fill[pairdotred] (\px,\py) circle[radius=1.2pt];}
  \draw[pairink, line width=0.5pt] (0,0) rectangle (1,1);
  \foreach \ptx/\ptl in {0/{0}, 0.25/{2,500}, 0.5/{5,000}, 0.75/{7,500}, 1/{10,000}} {
    \draw[pairink, line width=0.4pt] (\ptx,0) -- ++(0,-2pt);
    \node[anchor=north] at ([yshift=-3.5pt]\ptx,0) {\ptl};
    \draw[pairink, line width=0.4pt] (0,\ptx) -- ++(-2pt,0);
    \node[anchor=east] at ([xshift=-3.5pt]0,\ptx) {\ptl};
  }
  \node[rotate=90, anchor=south] at ([xshift=-\pairylab]0,0.5) {\pairylabel};
  \node[anchor=north] at ([yshift=-15pt]0.5,0) {step time of the unpublished solution};
  \pairkeynode
\end{tikzpicture}
}
\caption{The 51 same-wave pairs plotted by step time. Step time is the nonce value modulo 10,000.
The published nonce has the larger step time in 47 pairs (above the diagonal)
and the smaller one in 4 pairs (below).
}\label{fig:pairstep}
\end{figure}